\newcommand{\CLASSINPUTbottomtextmargin}{1.0in}
\newcommand{\CLASSINPUTtoptextmargin}{0.8in}
\documentclass[lettersize,journal]{IEEEtran}
\usepackage{fancyhdr}
\usepackage{epsfig}
\usepackage{threeparttable}
\usepackage{epsf,epsfig}
\usepackage{amsthm}
\usepackage[cmex10]{amsmath}
\usepackage{amssymb, amsfonts}
\usepackage[noadjust]{cite}
\usepackage{dsfont}
\usepackage{subfigure}
\usepackage{color}
\usepackage{soul}
\usepackage{amssymb}
\usepackage{accents}
\usepackage{algorithm}
\usepackage{diagbox}
\usepackage[english]{babel}
\usepackage{url}
\usepackage{framed} 
\usepackage{multirow}
\usepackage{graphicx}
\usepackage{indentfirst}
\usepackage{url}
\usepackage{framed} 
\usepackage[colorlinks,
linkcolor=blue,
anchorcolor=blue,
citecolor=blue]{hyperref}
\newtheorem{theorem}{Theorem}

\newtheorem{lemma}{Lemma}

\newtheorem{remark}{Remark}
\def\phi{\varphi}

\def\({\left(}
\def\){\right)}

\def\b0{{\mathbf{0}}}

\allowdisplaybreaks[2]
\def\bf#1{\mathbf{#1}}

\usepackage{mathrsfs}
\usepackage{algorithm}
\usepackage{algorithmic}
\usepackage[justification=centering]{caption}
\begin{document}	
	\pagestyle{empty}
	\title{\huge Scalable Semantic Division Multiple Access}
	\author{Maojun Zhang, Yulin Shao, Jianhao Huang, Guangxu Zhu, Kaibin Huang
	\thanks{
	M. Zhang, Y. Shao, J. Huang, and K. Huang  is with the Department of Electrical and Computer Engineering, the University of Hong Kong,  China. 
    G. Zhu is with the Shenzhen Research Institute of Big Data, Shenzhen, China. 

	}	
	}
	\maketitle
	\thispagestyle{empty}
	\vspace{-20mm}
	\begin{abstract}
Efficient multiple access has long been a fundamental objective of wireless communication systems. Recently, deep joint source--channel coding (DeepJSCC) has emerged as a promising paradigm for semantic communication, yet extending it to scalable multiple-access scenarios remains challenging. A DeepJSCC encoder learns a latent feature space that enables the desired signal to be distinguished from Gaussian channel noise. In a multi-user system with a shared encoder, however, the interfering features follow a structured distribution similar to that of the desired feature, making inter-user interference more detrimental than Gaussian noise of the same power and complicating theoretical analysis. Existing learning-based multiple-access schemes either employ user-specific models, thereby limiting scalability, or randomize the inter-user interference without reducing its power or improving the effective signal-to-interference-plus-noise ratio (SINR).
To overcome these limitations, we propose scalable semantic division multiple access (SSDMA), in which all users share a common DeepJSCC model and transmit over fully overlapping channel resources. At the transmitters, user-specific interleavers provide lightweight access signatures and transform the structured inter-user interference into Gaussian-like noise. Exploiting the reversibility of interleaving, we further develop a diffusion-Transformer-assisted successive interference cancellation (SIC) receiver that iteratively estimates and cancels the inter-user interference, thereby progressively improving the effective SINR of each user. 
Extrinsic-information extraction and damping are further incorporated to stop correlated errors from accumulating across iterations. On the theoretical side, we show that making features easier to denoise can come at the cost of source fidelity. We characterize this reconstruction–denoising tradeoff via a distortion lower bound over Gaussian channels, and predict the receiver's final SINR through a fixed-point analysis. Experiments over additive white Gaussian noise (AWGN) and Rayleigh fading channels show that SSDMA substantially outperforms existing multi-user DeepJSCC schemes 
and achieves a superior reconstruction-quality region compared with orthogonal multiple access.

\end{abstract}
	
	\vspace{-2mm}
	 
	\section{Introduction} 
Efficient multiple access \cite{chen2020massive,cai2017modulation,dai2015non, mao2022rate}, which enables multiple devices to share limited wireless resources, has long been a fundamental objective of wireless communication systems. Recently, driven by the explosive growth of data-intensive applications such as augmented/virtual reality and embodied artificial intelligence (AI), communication systems are transforming from conventional bit-level to semantic-level transmission \cite{lan2021semantic,qin2022semantic,gunduz2022beyond,shao2024theory}. One key enabling technique is deep joint source-channel coding (DeepJSCC) \cite{gunduz2025joint}, which directly maps source signals to channel symbols through neural networks and has demonstrated strong adaptability and robustness for data transmission across diverse modalities, including text \cite{xie2021deep}, images \cite{bourtsoulatze2019deep,dai2022nonlinear}, audio \cite{weng2021semantic}, and video \cite{tung2022deep,wang2022wireless}. Nevertheless, these advances have been achieved primarily in point-to-point settings, where the receiver only needs to recover the desired source from channel impairments. In multiple-access systems, the receiver must additionally distinguish multiple superimposed learned features and suppress their structured inter-user interference. Extending DeepJSCC from point-to-point transmission to scalable multiple access therefore remains nontrivial.

For multiple access, two fundamental challenges are user identification and inter-user interference mitigation. A straightforward approach for extending DeepJSCC to multi-user transmission is to exploit established physical-layer dimensions, including time, frequency, and the spatial dimension enabled by multiple antennas. In the time-frequency domain, the authors in \cite{kurka2021bandwidth} developed a bandwidth-agile DeepJSCC scheme adaptable to different bandwidth budgets, which was subsequently extended to broadcast channels in \cite{wang2026computation}. Considering the heterogeneous quality of individual subchannels, \cite{yan2022resource} further optimized subchannel allocation to maximize reconstruction quality. For orthogonal frequency-division multiplexing (OFDM) systems, \cite{yang2022ofdm} jointly optimized DeepJSCC with explicit OFDM modules, including channel estimation and equalization, whereas \cite{shao2022semantic} developed a transmission scheme with reduced peak-to-average power ratio (PAPR).
Beyond orthogonal time-frequency resources, recent studies have exploited the spatial dimension. The authors in \cite{xie2022task} integrated semantic coding with multi-antenna transmission and employed a linear minimum mean-square error (LMMSE) detector for interference suppression and signal recovery. An adaptive DeepJSCC scheme for multiple-input multiple-output (MIMO) channels was subsequently proposed in \cite{wu2024deep}, where channel state information (CSI) was transformed into a learnable channel heat map and incorporated into both the encoder and decoder. In addition to channel adaptation, \cite{liang2023semantic} exploited the unequal importance of semantic symbols to further improve reconstruction performance. For downlink multi-user MIMO transmission, given the metric heterogeneity between semantic reconstruction and conventional bit transmission, the authors in \cite{zhang2025beamforming} developed a precoding algorithm accommodating both types of performance metrics. The joint optimization of precoding and DeepJSCC was further investigated in \cite{wu2024deepjoint}, yielding additional performance gains. Meanwhile, to eliminate the pilot overhead required for channel estimation, pilot-free transmission schemes exploiting the intrinsic statistical structure of semantic features were studied in \cite{chen2024pilot,jiang2025blind}. Despite this progress, existing approaches still support multiple access primarily through conventional time, frequency, or spatial dimensions. The potential of the learned semantic feature space as an additional native dimension for user separation and interference mitigation requires further exploration. 

Beyond adapting DeepJSCC to predefined physical-layer resources, recent studies have explored multiple access directly in the learned feature domain. In this context, multiple users transmit their encoded features over fully overlapping channel resources, such that their signals are superposed at the receiver. Recent studies \cite{liang2024orthogonal,zhang2025rethinking} have revealed that the structured inter-user interference is usually more detrimental than Gaussian noise of the same power, which poses a major obstacle to feature-domain multiple access. To address this issue, \cite{liang2024orthogonal} proposed to assign each user an independently trained DeepJSCC encoder-decoder pair, thereby producing distinguishable user-specific feature representations. Building on this, the deep multiple access (DeepMA) scheme \cite{zhang2023deepma} jointly trained multiple user-specific DeepJSCC transceivers in the presence of signal superposition to explicitly mitigate inter-user interference. An interference-aware progressive training strategy was further proposed in \cite{yilmaz2026learning} to extend the system to additional users. Other studies \cite{liang2023semantic,xie2025multi} employed successive interference cancellation (SIC), in which interfering signals are iteratively decoded, re-encoded, and subtracted from the received signal. These works demonstrate the potential of learned feature representations for non-orthogonal multiple access. Nevertheless, they rely heavily on user-specific model parameters. Consequently, the number of models, training complexity, and storage overhead increase with the number of users, while admitting new users may require additional training. This dependence limits their scalability and flexibility in practical multi-user scenarios.

To decouple user identification from model parameters, \cite{zhang2025rethinking} introduced user-specific random permutations to interleave semantic features, thereby allowing all users to share a common DeepJSCC model. 
This scheme is further improved in \cite{wang2026sidma} by actively selecting better interleaving patterns.  
The key observation is that, after applying a mismatched inverse interleaver, the interfering feature is randomly reordered and exhibits approximately Gaussian statistics. User-specific interleavers can therefore serve as lightweight access signatures while enabling a unified management of inter-user interference and channel noise. Nevertheless, interleaving is energy preserving and, by itself, does not improve the effective signal-to-interference-plus-noise ratio (SINR). Consequently, the scheme in \cite{zhang2025rethinking} still requires an additional resource dimension, such as spatial multiplexing through beamforming, to suppress interference. These observations motivate the following fundamental question: \emph{Can scalable multiple access be realized over fully overlapping channel resources while retaining a common DeepJSCC model and sufficiently high effective SINRs for all users?} Addressing this question requires a unified design that simultaneously enables lightweight user identification, scalable model sharing, and effective interference suppression.

To this end, we propose scalable semantic division multiple access (SSDMA). We consider an uplink system in which a single-antenna receiver simultaneously serves multiple single-antenna transmitters. All users share a common DeepJSCC model and transmit their semantic features over fully overlapping channel resources, while user-specific interleavers distinguish the users and transform the interference observed after inverse interleaving into an approximately Gaussian disturbance. Exploiting the reversibility of the interleavers, we develop a diffusion-Transformer-assisted parallel SIC receiver that iteratively reconstructs and cancels inter-user interference. We further show that enhanced feature denoisability may come at the cost of reduced source reconstructability and theoretically characterize this fundamental tradeoff. Finally, we analyze the iterative receiver through the mean-squared error (MSE) curve of the denoiser. The main contributions are summarized as follows:

\begin{itemize}
    \item \textbf{Scalable Semantic Multiple Access Framework:}~ We propose SSDMA, which enables multiple users to share both a common DeepJSCC model and fully overlapping channel resources. User-specific interleavers serve as lightweight access signatures and transform the interference observed by each user into an approximately Gaussian disturbance.

    \item \textbf{Diffusion-Aided Parallel Iterative Decoding:}~ We develop a denoising-aided parallel SIC receiver that iteratively reconstructs and cancels inter-user interference in the semantic feature domain. Extrinsic-information extraction and damping are incorporated to suppress error recirculation and stabilize the parallel iterations. The resulting receiver requires only one batched denoiser evaluation per iteration.

    \item \textbf{Theoretical Analysis:}~We establish two complementary analytical results. First, under an idealized model with a Gaussian source and an additive white Gaussian noise (AWGN) channel, we derive a lower bound on reconstruction distortion subject to a prescribed feature-denoising error constraint. Second, based on the denoiser's MSE curve, we derive a fixed-point characterization of the effective SINR achieved by the iterative receiver.

    \item \textbf{Experimental Results:}~ Extensive experiments over equal-gain AWGN and Rayleigh fading multiple-access channels demonstrate that SSDMA substantially improves reconstruction quality and scalability over existing DeepJSCC-based multiple-access schemes. Under the same channel-resource budget, SSDMA also achieves a superior reconstruction-quality region compared with orthogonal multiple access.
\end{itemize}

The remainder of this paper is organized as follows. Section \ref{sec:system-model} introduces the system model. Section \ref{sec: sic method} presents the proposed diffusion-denoising-aided SIC scheme. Section \ref{sec: jscc and denoising optimization} describes the architectures of the DeepJSCC model, feature denoiser, and signal-to-noise ratio (SNR) estimator, together with their training strategy and a theoretical analysis of the reconstruction-denoising tradeoff. Section \ref{sec:sic_performance_analysis} analyzes the performance of the proposed SIC receiver. Section \ref{sec: numerical results} presents numerical results, and Section \ref{sec: conclusion} concludes the paper.
\section{System Model}\label{sec:system-model}
\begin{figure*}[h] 
		\centering
		\includegraphics[width=1\linewidth]{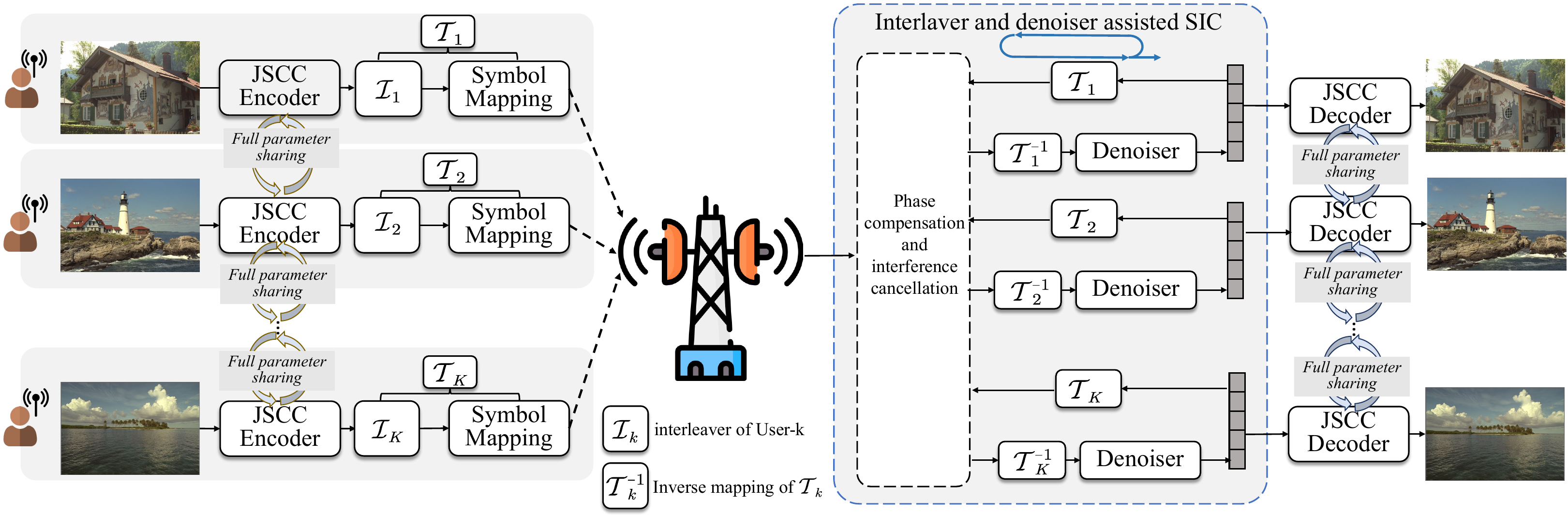}
		\vspace{0.5mm}
        \caption{Uplink multiple-access framework.}\label{Fig:system framework}
		\end{figure*}
We consider an uplink semantic multiple-access system with a single-antenna base station (BS) and $K$ single-antenna users. This setting is motivated by overloaded edge-AI uplinks, low-cost gateways, and large-scale robotic control networks, where many devices may share limited radio resources. The single-antenna case isolates feature-domain user separation from spatial multiplexing, while the proposed mechanism could also complement conventional time-, frequency-, and spatial-domain resource allocation.
As shown in Fig. \ref{Fig:system framework}, the users simultaneously transmit images to the BS over shared wireless resources. Let $\mathbf{I}_k \in \mathbb{R}^{3 \times H \times W}$ denote the image transmitted by user $k$, where $3$ is the number of color channels and $H$ and $W$ are the image height and width, respectively. The transmitter and receiver models are described in the following subsections.
	\subsection{Transmitter}\label{subsec:transmitter}
	For user $k$, a DeepJSCC encoder maps $\mathbf{I}_k$ directly to a real-valued latent feature $\mathbf{f}_k \in \mathbb{R}^{2N}$ as
\begin{equation}
    \mathbf{f}_k = \mathcal{F}(\mathbf{I}_k;\boldsymbol{\Theta}),
    \label{eq:jscc_encoding}
\end{equation}
where $\mathcal{F}(\cdot;\boldsymbol{\Theta})$ is the encoding function parameterized by $\boldsymbol{\Theta}$. The encoder normalizes the feature to $\mathbb{E}_{\mathbf{f}_k}[\|\mathbf{f}_k\|_2^2]/(2N)=1$, so the average power per real feature element is one. Pairing two real elements yields a complex channel symbol with average power $\mathbb{E}[\|\mathbf{z}_k\|_2^2]/N=2$; the interleaver preserves this power.
Unlike existing multi-user schemes that use user-specific models, we assume that all users share a common DeepJSCC encoder, namely, the same encoding function $\mathcal{F}(\cdot;\boldsymbol{\Theta})$ and parameters $\boldsymbol{\Theta}$. This unified encoder architecture avoids maintaining separate models for individual users and facilitates practical deployment.

The real-valued feature vector $\mathbf{f}_k$ is subsequently converted into a sequence of complex-valued channel symbols $\mathbf{z}_k \in \mathbb{C}^{N}$ according to
\begin{equation}
    \mathbf{z}_k = \mathcal{T}_k(\mathbf{f}_k),
    \label{eq:real_to_complex_mapping}
\end{equation}
where $\mathcal{T}_k(\cdot):\mathbb{R}^{2N}\rightarrow\mathbb{C}^{N}$ denotes the user-specific feature-to-symbol transformation. As detailed in Section~\ref{sec: sic method}, this transformation applies a user-specific interleaving operation followed by a deterministic real-to-complex mapping.

Finally, user $k$ transmits $\mathbf{z}_k$ to the BS. 
\subsection{Receiver}\label{subsec:receiver}
The users transmit their channel-symbol sequences $\{\mathbf{z}_k\}_{k=1}^{K}$ over the shared wireless resources, where each element of $\mathbf{z}_k$ occupies one channel use. The signal received at the BS is therefore the superposition of all user signals:
\begin{equation}
    \mathbf{y}
    = \sum_{k=1}^{K} \sqrt{p_k} h_k \mathbf{z}_k
    + \mathbf{n},
    \label{eq:received_signal}
\end{equation}
where $\mathbf{y} \in \mathbb{C}^{N}$ is the received symbol sequence, $p_k$ is the transmit-power scaling coefficient of user $k$, and $h_k$ is its channel coefficient. Thus, the average power per transmitted complex symbol is $2p_k$. The additive complex Gaussian noise satisfies $\mathbf{n}\sim\mathcal{CN}(\mathbf{0},2\sigma_{\mathrm{R}}^2\mathbf{I}_N)$, where $\sigma_{\mathrm{R}}^2$ is the variance of each real or imaginary component. Equivalently, $\mathcal{R}(\mathbf{n})\sim\mathcal{N}(\mathbf{0},\sigma_{\mathrm{R}}^2\mathbf{I}_{2N})$.

We assume that the transmitters have no access to CSI, whereas the receiver perfectly knows the CSI and the power coefficients $\{p_k\}_{k=1}^{K}$. The receiver seeks to recover the latent feature of each user from $\mathbf{y}$ in the presence of multi-user interference and channel noise. The multi-user detection method is presented in Section~\ref{sec: sic method}. Let $\hat{\mathbf{f}}_k$ denote the recovered feature associated with $\mathbf{f}_k$. The reconstructed image of user $k$ is obtained using a common DeepJSCC decoder as
\begin{equation}
    \hat{\mathbf{I}}_k
    = \mathcal{D}(\hat{\mathbf{f}}_k,\gamma_k;\boldsymbol{\Phi}),
    \label{eq:jscc_decoding}
\end{equation}
where $\mathcal{D}(\cdot;\boldsymbol{\Phi})$ is the decoding function parameterized by $\boldsymbol{\Phi}$, which maps $\hat{\mathbf{f}}_k$ to the image domain.
$\gamma_k$ denotes the effective SNR estimate supplied to the decoder; its iterative estimate is specified in Section~\ref{subsec: sic decoding}.
As with the encoder, the decoder and its parameters $\boldsymbol{\Phi}$ are shared by all users.

The considered framework poses two main challenges. First, to fully exploit semantic-domain multiple access, the users are separated neither by conventional resource dimensions, such as time or frequency, nor by spatial multiplexing. Moreover, unlike power-domain non-orthogonal multiple access (NOMA), the framework does not designate primary and secondary users by imposing distinct power constraints. The user signals are therefore directly superposed on the same channel resources, producing severe inter-user interference that must be mitigated. Second, practical deployment requires a common DeepJSCC encoder and decoder for all users. This constraint precludes existing training-based feature-division multiple-access schemes that rely on user-specific joint source-channel coding (JSCC) models. The semantic interleaving and SIC scheme described next addresses these challenges while retaining simultaneous multi-user transmission in the semantic feature domain.

\section{Semantic Interleave and SIC Decoding}\label{sec: sic method}
This section describes user separation through semantic interleaving and the subsequent iterative interference-cancellation receiver.
\subsection{Interleaver-Based User Separation}
As shown in \eqref{eq:received_signal}, the user signals are fully superposed at the receiver. We distinguish them by applying a user-specific interleaver $\mathcal{I}_k(\mathbf{f}_k)=\mathbf{P}_k\mathbf{f}_k$ before transmission. 
A general linear transformation of the high-dimensional feature would incur substantial storage and computation. We therefore choose $\mathbf{P}_k\in\{0,1\}^{2N\times 2N}$ as a permutation matrix with exactly one nonzero entry in each row and column. This operation requires no user-specific trainable parameters and can be implemented by reindexing the feature elements. The user-specific transformation $\mathcal{T}_k(\cdot)$ and its inverse are
\begin{align}
    \mathbf{z}_k
    &=\mathcal{T}_k(\mathbf{f}_k)
      =\mathcal{C}\!\left(\mathbf{P}_k\mathbf{f}_k\right),
      \label{eq:user_transform}\\
    \mathbf{f}_k
    &=\mathcal{T}_k^{-1}(\mathbf{z}_k)
      =\mathbf{P}_k^{-1}\mathcal{R}(\mathbf{z}_k),
      \label{eq:inverse_user_transform}
\end{align}
where $\mathcal{C}:\mathbb{R}^{2N}\rightarrow\mathbb{C}^{N}$ pairs real elements into complex symbols, and $\mathcal{R}=\mathcal{C}^{-1}$ reverses this mapping. Specifically, for $1\leq i\leq N$, $[\mathcal{C}(\mathbf{v}_r)]_i=[\mathbf{v}_r]_i+\mathrm{j}[\mathbf{v}_r]_{i+N}$, while $[\mathcal{R}(\mathbf{v})]_i=\Re([\mathbf{v}]_i)$ and $[\mathcal{R}(\mathbf{v})]_{i+N}=\Im([\mathbf{v}]_i)$. Here, $\Re(\cdot)$ and $\Im(\cdot)$ denote the real and imaginary parts, respectively.

To obtain the observation associated with user $k$, write its channel coefficient as $h_k=|h_k|e^{\mathrm{j}\phi_k}$. The BS first compensates for the phase $\phi_k$ as follows. 
\begin{equation}
    \mathbf{y}_{\mathrm{eq},k}
    =e^{-\mathrm{j}\phi_k} \mathbf{y}.
    \label{eq:equalized_signal}
\end{equation}
Applying the inverse transformation associated with user $k$ yields
\begin{align} 
    \mathbf{r}_k
    &\triangleq
    \mathcal{T}_k^{-1}(\mathbf{y}_{\mathrm{eq},k})
    \nonumber\\
    &=
    \alpha_k\mathbf{f}_k
    +
    \underbrace{\sum_{\substack{j=1,j\neq k}}^{K}
    \alpha_j
    \mathcal{T}_k^{-1}
    \left(
        e^{\mathrm{j}(\phi_j-\phi_k)}
        \mathcal{T}_j(\mathbf{f}_j)
    \right)}_{\mathrm{interference}}
    +\underbrace{\widetilde{\mathbf{n}}_k}_{\mathrm{noise}}, \label{eq:inverse_transformed_signal}
\end{align}
where $\alpha_k=\sqrt{p_k}|h_k|$ and $\widetilde{\mathbf{n}}_k=\mathcal{T}_k^{-1}(e^{-\mathrm{j}\phi_k}\mathbf{n})$. Because phase rotation and permutation preserve isotropic Gaussian noise, we have $\widetilde{\mathbf{n}}_k\sim\mathcal{N}(\mathbf{0},\sigma_{\mathrm{R}}^2\mathbf{I}_{2N})$.

For $j\neq k$, applying the inverse interleaver of user $k$ to the feature of user $j$ yields
$\mathbf{P}_k^{-1}\mathbf{P}_j\mathbf{f}_j$, where
$\mathbf{P}_k^{-1}\mathbf{P}_j$ is also a permutation matrix. Previous empirical results~\cite{zhang2025rethinking} suggest that the resulting interference can be approximated by Gaussian noise with two main observations: first, shuffled features substantially overlap with Gaussian samples in the low-dimensional t-distributed stochastic neighbor embedding (t-SNE), indicating similar empirical structures; second, different shuffled features with equal interference power yield comparable reconstruction performance, which is also close to that obtained under Gaussian noise. These observations support a Gaussian approximation for the interference after mismatched inverse interleaving, although they do not establish exact Gaussianity. The following lemma characterizes the equivalent observation under an explicit idealized assumption on the interleavers.

\begin{lemma}
\label{lem:equivalent_gaussian_observation}
\emph{For a family of invertible interleavers
$\{\mathcal{I}_k\}_{k=1}^{K}$, with
$\mathcal{I}_k(\mathbf{f})=\mathbf{P}_k\mathbf{f}$ and
$\mathcal{T}_k=\mathcal{C}\circ\mathcal{I}_k$, such that 
$\mathcal{I}_k^{-1}(\mathcal{I}_j(\mathbf{f}_j)) \sim \mathcal{N}(\mathbf{0},\mathbf{I}_{2N})$, for
$j\neq k$. Then the observation of
user $k$ can be expressed as}
\begin{equation}
    \mathbf{r}_k
    =\alpha_k\mathbf{f}_k+\tau_k\bar{\mathbf{n}}_k,
    \qquad
    \tau_k^2
    =\sigma_{\mathrm{R}}^2+\sum_{j\neq k}\alpha_j^2,
    \label{eq:equivalent_user_observation}
\end{equation}
\emph{where $\bar{\mathbf{n}}_k\sim
\mathcal{N}(\mathbf{0},\mathbf{I}_{2N})$ is independent of $\mathbf{f}_k$.
}\end{lemma}
\begin{proof}
    The detailed proof is provided in Appendix \ref{app:proof_equivalent_gaussian_observation}.
\end{proof}
Lemma \ref{lem:equivalent_gaussian_observation} reveals that user-specific interleaving converts the received signal into an equivalent Gaussian observation. This property enables inter-user interference and channel noise to be handled within a unified framework, thereby avoiding user-specific DeepJSCC models. Nevertheless, interleaving only reorders feature elements and therefore does not improve the effective SINR. For example, with two users of equal received power and negligible channel noise, each user has an SINR of $0$~dB. An interference cancellation mechanism is therefore required.
    \subsection{SIC Decoding}\label{subsec: sic decoding}
The BS jointly observes all user signals. Unlike channel noise, the contribution of an interfering user can be reconstructed and subtracted if its feature can be estimated reliably. For a target user $k$ and an interfering user $o\neq k$, let $\hat{\mathbf{f}}_o$ denote the estimate of $\mathbf{f}_o$. Using the same phase and power conventions as in \eqref{eq:inverse_transformed_signal}, the cancellation operation gives
\begin{align}
\mathbf{r}_k
&-\alpha_o\mathcal{T}_k^{-1}\!\left(
e^{\mathrm{j}(\phi_o-\phi_k)}
\mathcal{T}_o(\hat{\mathbf{f}}_o)\right)\nonumber\\
&=\alpha_k\mathbf{f}_k
+\alpha_o\mathcal{T}_k^{-1}\!\left(
e^{\mathrm{j}(\phi_o-\phi_k)}
\mathcal{T}_o(\mathbf{f}_o-\hat{\mathbf{f}}_o)\right)\nonumber\\
&\quad+\sum_{\substack{j=1\\j\neq k,\,j\neq o}}^{K}
\alpha_j\mathcal{T}_k^{-1}\!\left(
e^{\mathrm{j}(\phi_j-\phi_k)}
\mathcal{T}_j(\mathbf{f}_j)\right)
+\widetilde{\mathbf{n}}_k.
\label{eq:single_user_cancellation}
\end{align}
As $\hat{\mathbf{f}}_o$ approaches $\mathbf{f}_o$, $\|\mathbf{f}_o-\hat{\mathbf{f}}_o\|_2 \rightarrow 0$, and the residual contribution of user $o$ in \eqref{eq:single_user_cancellation} vanishes. This motivates a feature denoiser for feature estimation. For a normalized real-valued observation $\mathbf{u}=\alpha\mathbf{f}+\sqrt{1-\alpha^2}\,\boldsymbol{\xi}$, where $\boldsymbol{\xi}\sim\mathcal{N}(\mathbf{0},\mathbf{I}_{2N})$ and $\gamma=\alpha^2/(1-\alpha^2)$, the denoiser learns to produce
\begin{align}
\hat{\mathbf{f}}=\mathcal{G}(\mathbf{u},\gamma;\boldsymbol{\Psi}).
\end{align}
Here, $\boldsymbol{\Psi}$ denotes the trainable parameters. The denoiser minimizes the feature MSE, i.e., $\boldsymbol{\Psi}^{*}=\arg\min_{\boldsymbol{\Psi}}\mathbb{E}\left[\|\mathbf{f}-\mathcal{G}(\mathbf{u},\gamma;\boldsymbol{\Psi})\|_2^2\right]$. The detailed design shall be provided in Section~\ref{sec: jscc and denoising optimization}.

In general, a higher input SINR leads to more accurate feature estimation. Therefore, once an improved estimate $\tilde{\mathbf{f}}_o$ is obtained, the interference contributed by user $o$ can be more accurately reconstructed and suppressed, which increases the effective SINR of the remaining users. The resulting SINR improvement further enhances their feature estimates and, consequently, facilitates more accurate interference mitigation in subsequent decoding stages. This positive feedback motivates a successive interference mitigation procedure based on iterative feature denoising and interference cancellation.

We use SIC to describe iterative cancellation of reconstructed user contributions. Within each iteration, however, user updates can be scheduled sequentially or in parallel. A conventional Gauss-Seidel (GS) schedule processes the users sequentially.
When decoding user $k$, GS uses the current-iteration estimates of users $1,\ldots,k-1$ and the previous-iteration estimates of users $k+1,\ldots,K$. This schedule creates an inter-user dependency: user $k$ cannot be processed before user $k-1$. Thus, its $K$ denoising steps are sequential within each iteration.

To eliminate this sequential dependency, we adopt parallel interference cancellation, in which all users reconstruct the interference using the messages generated in the previous iteration. Accordingly, the input to the denoiser of user $k$ at iteration $t$ is
\begin{align}
\tilde{\mathbf{f}}_k^{(t)}
=
\frac{1}{\alpha_k}
\left[
\mathbf{r}_k
-
\sum_{j\neq k}
\alpha_j
\mathcal{T}_k^{-1}
\left(
e^{\mathrm{j}(\phi_j-\phi_k)}
\mathcal{T}_j
\left(
\mathbf{m}_j^{(t-1)}
\right)
\right)
\right],
\label{eq:parallel_ic}
\end{align}
where $\mathbf{m}_j^{(t-1)}$ denotes the feedback message of user $j$ generated in the last iteration. Since \eqref{eq:parallel_ic} depends only on $\{\mathbf{m}_j^{(t-1)}\}_{j=1}^{K}$, the feature estimates of all users can be updated simultaneously.

Nevertheless, directly feeding the denoised posterior estimate back into \eqref{eq:parallel_ic}, i.e., $\mathbf{m}_k^{(t)}=\hat{\mathbf{f}}_k^{(t)}$, may repeatedly propagate correlated estimation errors across iterations. To illustrate this issue, 
we first normalize the instantaneous power of $\tilde{\mathbf{f}}_k^{(t)}$ as
\begin{align}
\bar{\mathbf{f}}_k^{(t)}&=\frac{\tilde{\mathbf{f}}_k^{(t)}}{\sqrt{\frac{1}{2N}\|\tilde{\mathbf{f}}_k^{(t)}\|_2^2}}.
\label{eq:feature_normalization}
\end{align}
Then define the input and posterior errors as
\begin{align}
\mathbf{a}_k^{(t)}&=\bar{\mathbf{f}}_k^{(t)}-\mathbf{f}_k,\label{eq: definition of a}\\
\mathbf{b}_k^{(t)}&=\hat{\mathbf{f}}_k^{(t)}-\mathbf{f}_k,\label{eq: definition of b}
\end{align}
where
$\hat{\mathbf{f}}_k^{(t)}
=
\mathcal{G}
\left(
\bar{\mathbf{f}}_k^{(t)},
\hat{\gamma}_k^{(t)}
\right)$, where $\hat{\alpha}_k^{(t)}=\mathcal{E}\!\left(\bar{\mathbf{f}}_k^{(t)}\right)$ and $\hat{\gamma}_k^{(t)}=(\hat{\alpha}_k^{(t)})^2/[1-(\hat{\alpha}_k^{(t)})^2]$.
Because $\hat{\mathbf{f}}_k^{(t)}$ is obtained from $\bar{\mathbf{f}}_k^{(t)}$, the posterior error $\mathbf{b}_k^{(t)}$ generally remains correlated with the input error $\mathbf{a}_k^{(t)}$. Consequently, directly reusing $\hat{\mathbf{f}}_k^{(t)}$ for interference reconstruction recycles part of the residual error already contained in $\bar{\mathbf{f}}_k^{(t)}$. Such correlated feedback yields error accumulation that affects convergence. 
To remove the input-correlated component from the posterior estimate, we introduce an extrinsic correction. 
Specifically, we first decompose the posterior error as follows. 
\begin{align}
\mathbf{b}_k^{(t)}
=
\rho_k^{(t)}
\mathbf{a}_k^{(t)}
+
\mathbf{q}_k^{(t)},
\label{eq:error_decomposition}
\end{align}
where $\rho_k^{(t)}=\frac{\mathbb{E}\left[\left(\mathbf{a}_k^{(t)}\right)^{\mathrm{T}}\mathbf{b}_k^{(t)}\,\middle|\,\hat{\gamma}_k^{(t)}\right]}{\mathbb{E}\left[\left\|\mathbf{a}_k^{(t)}\right\|_2^2\,\middle|\,\hat{\gamma}_k^{(t)}\right]}$ is the linear projection coefficient. By definition, the residual $\mathbf{q}_k^{(t)}$ satisfies $\mathbb{E}[(\mathbf{a}_k^{(t)})^{\mathrm{T}}\mathbf{q}_k^{(t)}\,|\,\hat{\gamma}_k^{(t)}]=0$ whenever the denominator is nonzero.

Substituting \eqref{eq:error_decomposition} into
$\hat{\mathbf{f}}_k^{(t)}
=
\mathbf{f}_k+\mathbf{b}_k^{(t)}$
gives
\begin{align}
\hat{\mathbf{f}}_k^{(t)}
=
\rho_k^{(t)}
\bar{\mathbf{f}}_k^{(t)}
+
\left(
1-\rho_k^{(t)}
\right)
\mathbf{f}_k
+
\mathbf{q}_k^{(t)}.
\label{eq:posterior_decomposition}
\end{align}
Therefore, the component
$\rho_k^{(t)}\bar{\mathbf{f}}_k^{(t)}$
represents the information inherited from the denoiser input. Removing this component and restoring the unit gain of $\mathbf{f}_k$ yields the extrinsic estimate
\begin{align}
\hat{\mathbf{f}}_{k,\mathrm{ext}}^{(t)}
=
\frac{
\hat{\mathbf{f}}_k^{(t)}
-
\rho_k^{(t)}
\bar{\mathbf{f}}_k^{(t)}
}{
1-\rho_k^{(t)}
}.
\label{eq:extrinsic_estimate}
\end{align}
Its estimation error is $\hat{\mathbf{f}}_{k,\mathrm{ext}}^{(t)}-\mathbf{f}_k=\mathbf{q}_k^{(t)}/(1-\rho_k^{(t)})$. With the exact projection coefficient, this error is orthogonal to the input error $\mathbf{a}_k^{(t)}$.
%

Although the definition of $\rho_k^{(t)}$ involves the unknown ground-truth feature $\mathbf{f}_k$, it is required only during offline calibration. For a fixed denoiser, the correlation coefficient is primarily determined by the effective input SNR. 
We therefore construct an offline lookup table and determine the coefficient during inference as
\begin{align}
\rho_k^{(t)}
=
\operatorname{Lookup}
\left(
\hat{\gamma}_k^{(t)}
\right).
\label{eq:rho_lookup}
\end{align}
When $\mathcal{G}(\cdot)$ is the minimum mean-squared error (MMSE) estimator, the orthogonality principle further gives
\begin{align}
\mathbb{E}\!\left[\left(\mathbf{a}_k^{(t)}\right)^{\mathrm{T}}\mathbf{b}_k^{(t)}\,\middle|\,\hat{\gamma}_k^{(t)}\right]
=\mathbb{E}\!\left[\|\mathbf{b}_k^{(t)}\|_2^2\,\middle|\,\hat{\gamma}_k^{(t)}\right].
\end{align}
For a learned denoiser, we approximate $\rho_k^{(t)}$ from the conditional input and output MSEs as
\begin{align}
\rho_k^{(t)} 
\approx
\frac{
\mathbb{E}\!\left[\|\mathbf{b}_k^{(t)}\|_2^2\,\middle|\,\hat{\gamma}_k^{(t)}\right]
}{
\mathbb{E}\!\left[\|\mathbf{a}_k^{(t)}\|_2^2\,\middle|\,\hat{\gamma}_k^{(t)}\right]
}.
\label{eq:rho_mse_ratio}
\end{align}
The ratio in \eqref{eq:rho_mse_ratio} provides the coefficient used by the lookup table in \eqref{eq:rho_lookup}.

The extrinsic transformation removes the input-correlated error but may amplify the remaining error through the factor $1/(1-\rho_k^{(t)})$, particularly when $\rho_k^{(t)}$ approaches one. Moreover, inaccuracies in the estimated SNR, the lookup table, and the Gaussian approximation may cause abrupt variations in the extrinsic estimate. To stabilize the iterative process, we apply damping to the feedback message as
\begin{align}
\mathbf{m}_k^{(t)}
=
(1-\zeta)
\mathbf{m}_k^{(t-1)}
+
\zeta
\hat{\mathbf{f}}_{k,\mathrm{ext}}^{(t)},
\qquad
0<\zeta\leq 1.
\label{eq:damped_message}
\end{align}
The damping factor $\zeta$ controls how much new extrinsic information enters each iteration. A smaller $\zeta$ can limit error amplification and inaccurate interference reconstruction, whereas a larger $\zeta$ can accelerate convergence when the updates are stable. Damping controls the update magnitude, while the extrinsic correction removes the input-correlated component under the stated projection model. Both retain parallel user updates because $\mathbf{m}_k^{(t)}$ uses only previous-iteration messages and the current estimate of user $k$.

\begin{figure}[t] 
		\centering
		\includegraphics[width=1\linewidth]{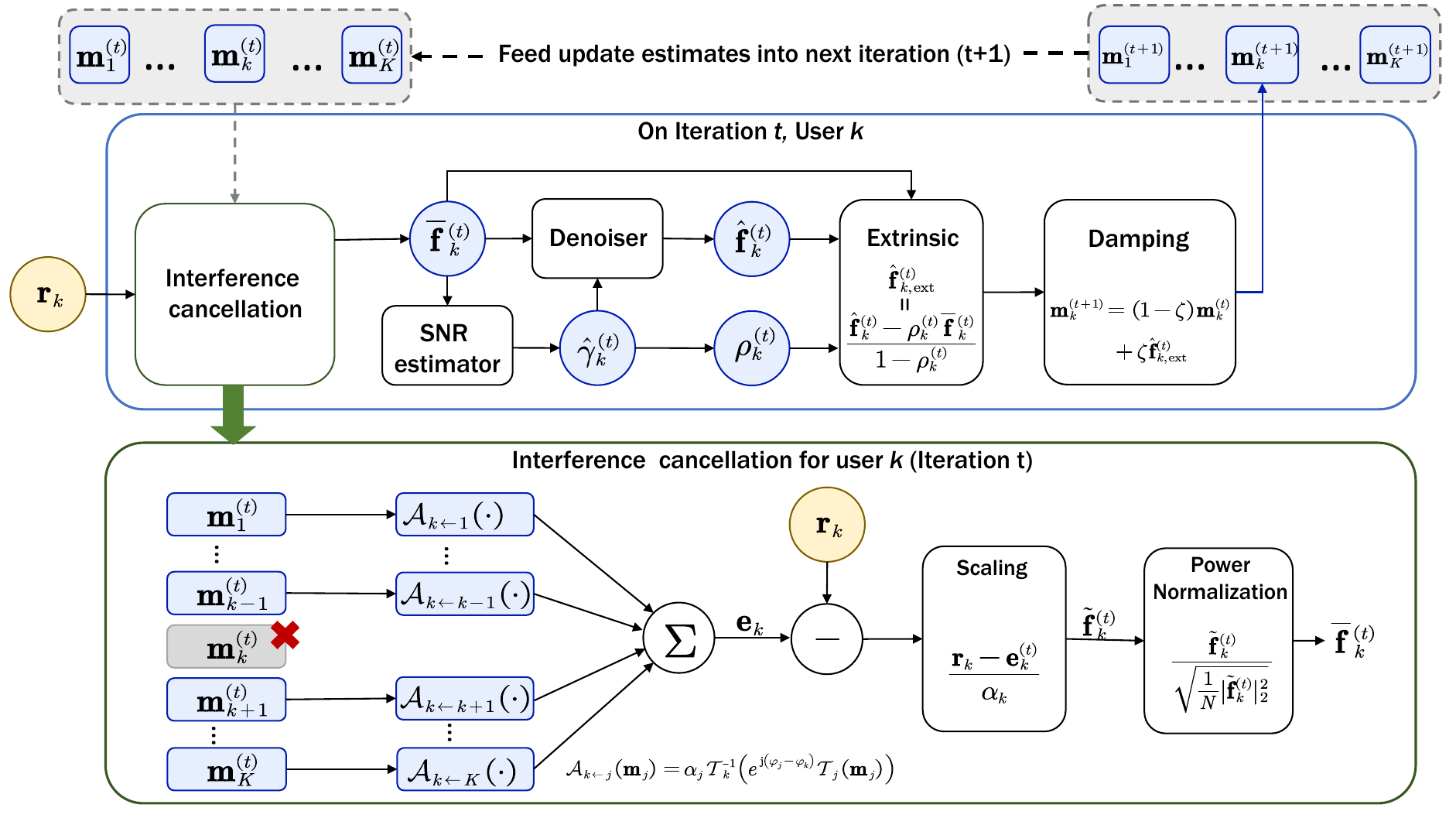}
		\vspace{0.5mm}
        \caption{Parallel SIC decoding procedure.}\label{Fig:sic procedure}
		\end{figure}

The signal flow is illustrated in Fig.~\ref{Fig:sic procedure}, and the complete parallel decoding procedure is summarized in Algorithm~\ref{alg:parallel_extrinsic_decode}.
\begin{algorithm}[t]
\footnotesize
\caption{Parallel Interference Cancellation With Extrinsic Denoising and Damping}
\label{alg:parallel_extrinsic_decode}

\begin{algorithmic}[1]

\renewcommand{\algorithmicrequire}{\textbf{Input:}}
\renewcommand{\algorithmicensure}{\textbf{Output:}}

\REQUIRE
Received signal $\mathbf{y}$;
CSI $\{h_k=|h_k|e^{\mathrm{j}\phi_k}\}_{k=1}^{K}$;
power coefficients $\{p_k\}_{k=1}^{K}$;
interleave mappings $\{\mathcal{T}_k\}_{k=1}^{K}$;
denoiser $\mathcal{G}(\cdot)$;
SNR estimator $\mathcal{E}(\cdot)$;
lookup table $\operatorname{Lookup}(\cdot)$;
damping factor $\zeta$;
maximum iterations $T_{\max}$.

\ENSURE
Reconstructed images $\{\hat{\mathbf{I}}_k\}_{k=1}^{K}$.

\STATE \textbf{Initialize:}
$t=1$ and $\mathbf{m}_k^{(0)}=\mathbf{0}$,
$\forall k\in\{1,\ldots,K\}$.

\FOR{$k=1,\ldots,K$ \textbf{ in parallel}}
    \STATE
    $\mathbf{r}_k
    =\mathcal{T}_k^{-1}
    \!\left(e^{-\mathrm{j}\phi_k}\mathbf{y}\right)$.
\ENDFOR

\WHILE{$t\leq T_{\max}$}

    \FOR{$k=1,\ldots,K$ \textbf{ in parallel}}

        \STATE
        $\displaystyle
        \mathbf{e}_k^{(t)}
        =
        \sum_{j\neq k}
        \alpha_j
        \mathcal{T}_k^{-1}
        \!\left(
        e^{\mathrm{j}(\phi_j-\phi_k)}
        \mathcal{T}_j
        \!\left(\mathbf{m}_j^{(t-1)}\right)
        \right)$.

        \STATE
        $\displaystyle
        \tilde{\mathbf{f}}_k^{(t)}=\frac{\mathbf{r}_k-\mathbf{e}_k^{(t)}}{\alpha_k}$,
        \quad
        $\bar{\mathbf{f}}_k^{(t)}=\frac{\tilde{\mathbf{f}}_k^{(t)}}{\sqrt{\frac{1}{2N}\|\tilde{\mathbf{f}}_k^{(t)}\|_2^2}}$, \quad
        $\displaystyle
        \hat{\alpha}_k^{(t)}
        =
        \mathcal{E}
        \!\left(\bar{\mathbf{f}}_k^{(t)}\right)$.

        \STATE
        $\displaystyle
        \hat{\gamma}_k^{(t)}
        =
        \frac{(\hat{\alpha}_k^{(t)})^2}{1-(\hat{\alpha}_k^{(t)})^2}$.

        \STATE
        $\displaystyle
        \hat{\mathbf{f}}_k^{(t)}
        =
        \mathcal{G}
        \!\left(
        \bar{\mathbf{f}}_k^{(t)},
        \hat{\gamma}_k^{(t)}
        \right)$,
        \quad
        $\displaystyle
        \rho_k^{(t)}
        =
        \operatorname{Lookup}
        \!\left(\hat{\gamma}_k^{(t)}\right)$.

        \STATE
        $\displaystyle
        \hat{\mathbf{f}}_{k,\mathrm{ext}}^{(t)}={\hat{\mathbf{f}}_k^{(t)}-\rho_k^{(t)}\bar{\mathbf{f}}_k^{(t)}}/{(1-\rho_k^{(t)})}$.

        \STATE
        $\displaystyle
        \mathbf{m}_k^{(t)}
        =
        (1-\zeta)\mathbf{m}_k^{(t-1)}
        +
        \zeta
        \hat{\mathbf{f}}_{k,\mathrm{ext}}^{(t)}$.

    \ENDFOR

    \STATE $t\leftarrow t+1$.

\ENDWHILE

\FOR{$k=1,\ldots,K$ \textbf{ in parallel}}
    \STATE
    $\displaystyle
    \hat{\mathbf{I}}_k
    =
    \mathcal{D}
    \!\left(
    \hat{\mathbf{f}}_k^{(T_{\max})},
    \hat{\gamma}_k^{(T_{\max})};\boldsymbol{\Phi}
    \right)$.
\ENDFOR
\end{algorithmic}
\end{algorithm}
\section{Joint JSCC and Denoising Optimization}\label{sec: jscc and denoising optimization}
As shown in Algorithm~\ref{alg:parallel_extrinsic_decode}, the proposed receiver uses a DeepJSCC model, a feature denoiser, and an SNR estimator. This section describes their architectures, training strategy, and reconstruction-denoising tradeoff.
\subsection{Model Architecture}
\subsubsection{JSCC Model}\label{subsubsec: jscc model}
	\begin{figure}[t] 
		\centering
		\includegraphics[width=\linewidth]{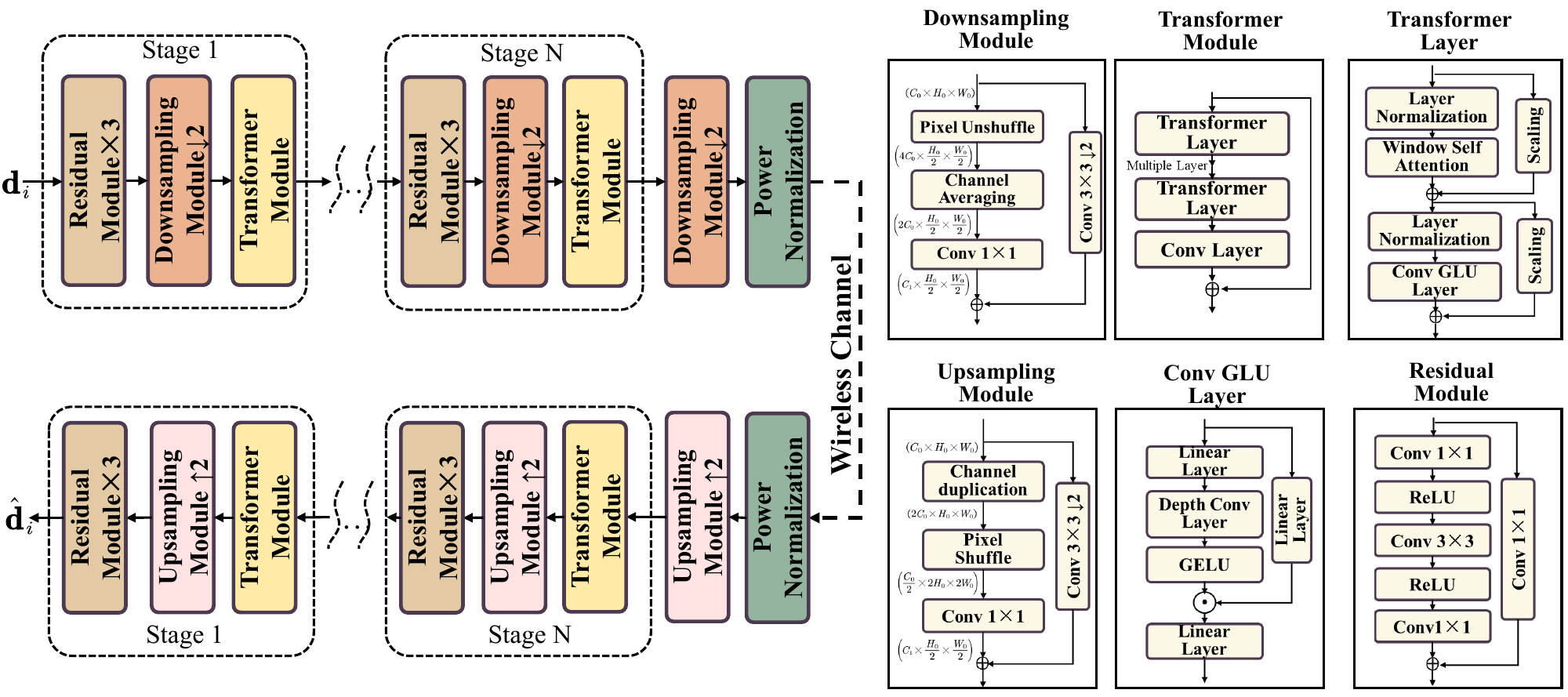}
		\vspace{1.0mm}
        \caption{{Model Architecture of JSCC Model}}\label{Fig:jscc model} 
		\end{figure}
We adopt the DeepJSCC backbone in~\cite{lu2025learned}. The encoder progressively compresses the input image through three stages, each containing three residual blocks, one downsampling block, and one Transformer block. 
This is followed by  
an additional downsampling block and a power-normalization layer, yielding the channel-input feature. 

We extend the JSCC model to accommodate variations in both SNR and channel bandwidth ratio (CBR). The SNR is embedded into each Transformer block to modulate its normalization and feature-scaling operations. Meanwhile, CBR adaptation follows~\cite{zhang2023predictive} by applying random tail masking along the channel dimension during training, such that only the feature channels allowed by the target CBR are retained for transmission.
\subsubsection{Denoiser Model} 
\begin{figure}[t]  
		\centering
		\includegraphics[width=1\linewidth]{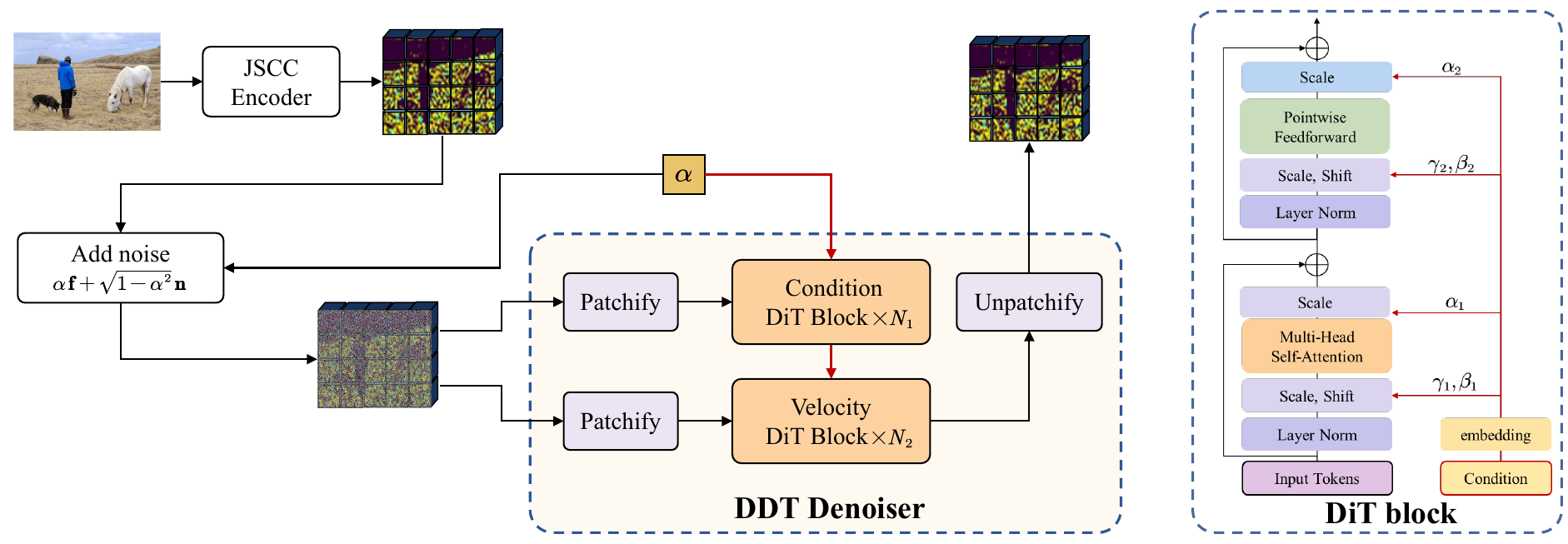}
		\vspace{0.5mm}
        \caption{{Model Architecture of Denoiser}}\label{Fig:denoiser model}
		\end{figure}

As described in Section~\ref{subsec: sic decoding}, the feature denoiser is required to suppress residual interference and channel noise in the semantic features. In this work, we adopt the frontier diffusion Transformer architecture in \cite{wang2026ddt}. As illustrated in Fig.~\ref{Fig:denoiser model}, the denoiser comprises $N_1+N_2$ diffusion Transformer (DiT) blocks, with $N_1=22$ and $N_2=6$. Conditioned on SNR information, the first $N_1$ blocks extract a semantic representation from the noisy feature. The remaining $N_2$ blocks use this representation and the noisy feature to reconstruct the clean feature. As shown on the right-hand side of Fig.~\ref{Fig:denoiser model}, each DiT block contains a self-attention module and injects conditioning information through the adaptive layer normalization (adaLN) mechanism.
  
As discussed in~\cite{zhang2025semantics}, 
the primary role of DiT in semantic communication is feature denoising rather than generation. 
Accordingly, 
we use the $\mathbf{x}$-prediction parameterization, which estimates the clean semantic feature directly rather than predicting noise or velocity. The continuous-valued SNR is supplied as conditioning information without conversion to a diffusion timestep.
\subsubsection{SNR Estimation Model}
At each iteration of interference cancellation, the denoiser requires the current effective SNR as conditioning information. To this end, a dedicated SNR estimation module is introduced. Given a noisy feature modeled as
$\tilde{\mathbf{f}}=\alpha\mathbf{f}+\sqrt{1-\alpha^2}\mathbf{n}$, the estimator aims to predict the signal coefficient $\alpha$, from which the corresponding SNR can be obtained as $\gamma=\frac{\alpha^2}{1-\alpha^2}$. 
To preserve and exploit the spatial structure of the semantic feature, the input feature is processed by a sequence of two-dimensional residual convolutional blocks for hierarchical feature extraction. The extracted representation is subsequently aggregated and fed into a fully connected layer to estimate $\alpha$. The detailed architecture of the proposed SNR estimator is summarized in Table \ref{model structure of snr estimation model}.
	\begin{table}[t]
		\centering  %
		\caption{Parameters of the SNR 
		estimation module.}
		\vspace{3mm}
		\setlength{\tabcolsep}{1.5mm}{\begin{tabular}{ll}
		\hline
		Layer& Parameter\\
		\hline
		Layer 1 (input)& \begin{minipage}{4cm} \vspace{0.1cm}Input of size $c\times h \times w$, batch  of size 128, 100 epochs \vspace{0.1cm}\end{minipage} \\
		Layer 2 (residual block)&  \begin{minipage}{4cm} \vspace{0cm}output of size $2c\times h\times w $\vspace{0.1cm}\end{minipage} \\
		Layer 3 (residual block)&  \begin{minipage}{4cm} \vspace{0cm}output of size $4c\times h \times w$\vspace{0.1cm}\end{minipage} \\
		Layer 4 (residual block)&  \begin{minipage}{4cm} \vspace{0cm}output of size $8c\times h \times w$\vspace{0.1cm}\end{minipage} \\
		Layer 5 (residual block)&  \begin{minipage}{4cm} \vspace{0cm}output of size $16c\times h \times w$\vspace{0cm}\end{minipage} \\
		Layer 6 (average pool)& output of size $16c\times1 \times 1$\\
		Layer 7 (flatten) \\
		Layer 9 (fully-connected)& $1$ output neuron\\
		Layer 10 (activation)  & Sigmoid\\
		Layer 11 output layer &  \begin{minipage}{4cm} \vspace{0cm}Adam optimizer, learning rate of 0.001, MSE metric\vspace{0cm}\end{minipage} \\
		\hline
		\end{tabular}}
		\label{model structure of snr estimation model}
		\vspace{-6mm}
		\end{table}
\subsection{Training Strategy}\label{subsec: training strategies}
We train the DeepJSCC model, SNR estimator, and feature denoiser across a range of SNRs and CBRs. 
Since the denoiser operates in the latent space produced by the DeepJSCC encoder, 
we consider jointly training the DeepJSCC models and denoiser, allowing the learned feature representation to facilitate both image reconstruction and feature denoising. 

\begin{figure}[t] 
		\centering
		\includegraphics[width=1\linewidth]{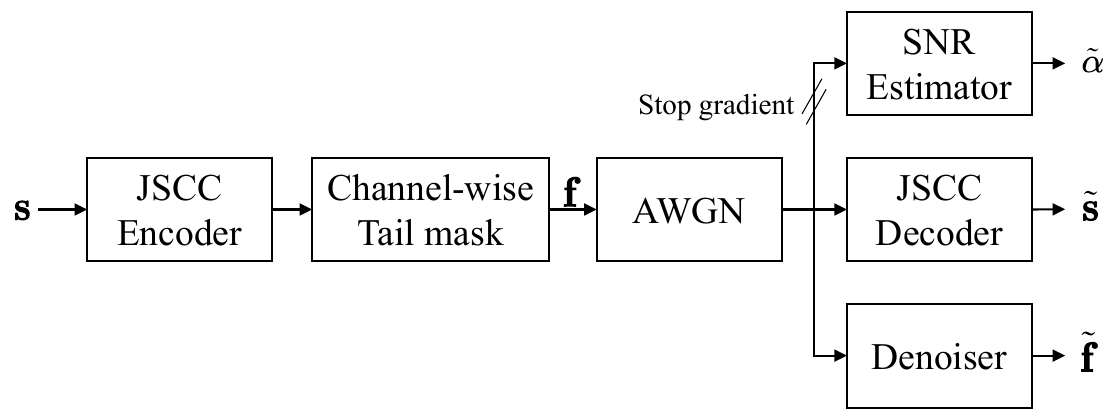}
		\vspace{0.5mm}
        \caption{Training information flow.}\label{Fig:information flow}
		\end{figure}

The SNR estimator predicts the signal coefficient $\alpha$ from the noisy feature. Although it is trained alongside the other modules, a stop-gradient operation prevents its loss from updating the DeepJSCC encoder or feature denoiser. Its input is
$
    \tilde{\mathbf{f}}_{\mathrm{SNR}}
    =
    \operatorname{sg}\!\left(
        \alpha\mathbf{f}
        +
        \sqrt{1-\alpha^2}\mathbf{n}
    \right),
$ where $\operatorname{sg}(\cdot)$ denotes the stop-gradient operator. 
The training diagram is presented in Fig. \ref{Fig:information flow}.

To conclude, the overall training objective is given by
\begin{align}
\mathcal{L}
=\mathbb{E}\!\left[
\frac{\lambda}{3HW}\left\|\hat{\mathbf{s}}-\mathbf{s}\right\|_2^2
+\frac{1}{2N}\|\hat{\mathbf{f}}-\mathbf{f}\|_2^2
+|\mathcal{E}\!(\operatorname{sg}(\tilde{\mathbf{f}}))-\alpha|^2
\right].
\label{eq:overall_loss}
\end{align}
Here, $\lambda$ weights the image pixel reconstruction loss relative to the feature denoising loss.
\begin{remark}
\emph{Diffusion-based denoisers have been widely employed in point-to-point semantic communication systems, primarily to improve the perceptual quality of reconstructed content. A common approach adopts a two-stage training strategy, in which the DeepJSCC model is trained first, followed by the training of the channel denoiser while keeping the DeepJSCC model fixed. In contrast, the denoiser in the proposed framework is designed to suppress not only channel noise but also inter-user interference. We therefore jointly train the DeepJSCC model and the denoiser, enabling the latent feature space and its associated denoising capability to be optimized in a unified manner.
}\end{remark}

\begin{remark}
\emph{As shown in \eqref{eq:overall_loss} and Algorithm~\ref{alg:parallel_extrinsic_decode}, feature denoising and image reconstruction affect different parts of the receiver. The denoiser determines the residual interference after cancellation and thus influences the effective SINR of each user. The DeepJSCC decoder determines reconstruction quality from the final feature estimate at a given effective SINR. Joint optimization balances these coupled objectives.
Nevertheless, these two objectives are not necessarily aligned. From the perspective of feature denoising alone, the minimum denoising error can be trivially attained if the latent feature space collapses to a single point. Such a degenerate representation, however, carries no information about the source image and thus cannot support meaningful image reconstruction. Conversely, a highly expressive feature space may preserve richer source information but can be more difficult to denoise reliably. This observation reveals an inherent tradeoff between feature denoisability and image reconstruction fidelity.
}\end{remark}
To examine the tradeoff between source reconstruction and feature denoising,
we conduct the following theoretical analysis. 
Let $\mathbf{s}\in\mathbb{R}^{k}$ denote the source vector and let
$\mathbf{f}=\mathcal{F}(\mathbf{s})\in\mathbb{R}^{n}$ denote the channel-input
feature produced by a deterministic encoder $\mathcal{F}$, satisfying $\frac{1}{n}\mathbb{E}\!\left[\lVert\mathbf{f}\rVert_{2}^{2}\right]\leq 1$. Define $\rho\triangleq n/k$.
The feature is transmitted over a real-valued AWGN channel as $\mathbf{y}_{\gamma}=\sqrt{\gamma}\,\mathbf{f}+\mathbf{n}$, where $\gamma\geq 0$ is the nominal SNR in linear scale and $\mathbf{n}\sim\mathcal{N}(\mathbf{0},\mathbf{I}_{n})$ is real Gaussian noise.
For a given encoder $\mathcal{F}$, define the per-feature-dimension denoising
distortion and the per-source-dimension reconstruction distortion as
\begin{subequations}
\label{eq:pointwise_mmse_metrics}
\begin{align}
    L_{D}^{\mathcal{F}}(\gamma)
    &\triangleq
    \frac{1}{n}\mathbb{E}\!\left[
        \left\lVert
        \mathbf{f}-\mathbb{E}[\mathbf{f}\mid\mathbf{y}_{\gamma}]
        \right\rVert_{2}^{2}
    \right],
    \label{eq:feature_denoising_mmse}\\
    L_{I}^{\mathcal{F}}(\gamma)
    &\triangleq
    \frac{1}{k}\mathbb{E}\!\left[
        \left\lVert
        \mathbf{s}-\mathbb{E}[\mathbf{s}\mid\mathbf{y}_{\gamma}]
        \right\rVert_{2}^{2}
    \right].
    \label{eq:source_reconstruction_mmse}
\end{align}
\end{subequations}
These quantities give the minimum MSE attainable by
the Bayes-optimal feature denoiser and source decoder, respectively, for the
given encoder. Hence, the distortion of any practical estimator cannot be
smaller than the corresponding MMSE metric in
\eqref{eq:pointwise_mmse_metrics}.

Let the operating linear-scale SNR $\Gamma$ be uniformly distributed over
$[\Gamma_{\mathrm{min}},\Gamma_{\mathrm{max}}]$, where
$0\leq\Gamma_{\mathrm{min}}<\Gamma_{\mathrm{max}}$, and define
$\Delta_{\Gamma}\triangleq\Gamma_{\mathrm{max}}-\Gamma_{\mathrm{min}}$.
The corresponding average distortions are
\begin{subequations}
\label{eq:average_mmse_metrics}
\begin{align}
    \bar{L}_{D}^{\mathcal{F}}
    &\triangleq
    \mathbb{E}_{\Gamma}\!\left[L_{D}^{\mathcal{F}}(\Gamma)\right]
    =\frac{1}{\Delta_{\Gamma}}
    \int_{\Gamma_{\mathrm{min}}}^{\Gamma_{\mathrm{max}}}
    L_{D}^{\mathcal{F}}(\gamma)\,d\gamma,
    \label{eq:average_denoising_mmse}\\
    \bar{L}_{I}^{\mathcal{F}}
    &\triangleq
    \mathbb{E}_{\Gamma}\!\left[L_{I}^{\mathcal{F}}(\Gamma)\right]
    =\frac{1}{\Delta_{\Gamma}}
    \int_{\Gamma_{\mathrm{min}}}^{\Gamma_{\mathrm{max}}}
    L_{I}^{\mathcal{F}}(\gamma)\,d\gamma.
    \label{eq:average_reconstruction_mmse}
\end{align}
\end{subequations}
The reconstruction-denoising tradeoff function is defined as
\begin{equation}
    Q(d)
    \triangleq
    \inf_{\substack{
        \mathcal{F}:\,\bar{L}_{D}^{\mathcal{F}}\leq d\\
        \frac{1}{n}\mathbb{E}[\lVert\mathbf{f}\rVert_{2}^{2}]\leq 1
    }}
    \bar{L}_{I}^{\mathcal{F}}.
    \label{eq:reconstruction_denoising_tradeoff}
\end{equation}

From \eqref{eq:feature_denoising_mmse}, we have\footnote{The detailed proof is provided in Lemma~\ref{lem:mutual_information_envelope} in the Appendix.}
\begin{equation}
    \bar{L}_{D}^{\mathcal{F}}
    \leq
    d_{\mathrm{max}}
    \triangleq
    \frac{1}{\Delta_{\Gamma}}
    \log\!\left(
        \frac{1+\Gamma_{\mathrm{max}}}{1+\Gamma_{\mathrm{min}}}
    \right).
    \label{eq:maximum_average_denoising_mmse}
\end{equation}
Therefore, the denoising constraint in \eqref{eq:reconstruction_denoising_tradeoff} is redundant for
$d\geq d_{\mathrm{max}}$. It suffices to consider the nontrivial range
$0\leq d\leq d_{\mathrm{max}}$.

\begin{theorem}
\label{thm:reconstruction_denoising_lower_bound}
\emph{Suppose that
$\mathbf{s}\sim\mathcal{N}(\mathbf{0},\sigma_{S}^{2}\mathbf{I}_{k})$. For any finite positive integers $k$ and $n$ and any
$d\in[0,d_{\mathrm{max}}]$, the tradeoff function in \eqref{eq:reconstruction_denoising_tradeoff} satisfies}
\begin{equation}
Q(d) \ge
\begin{cases}
\dfrac{\sigma_S^2 (1+\Gamma_{\min})^{-\rho}}{\Delta_\Gamma}
\Bigl[\bigl(1+\Gamma_{\rm max}\bigr)\mathrm{e}^{-\rho \Delta_\Gamma d}& \\

~~~~~~~~+ (1+\Gamma_{\min})\dfrac{\rho\mathrm{e}^{(1-\rho)\Delta_\Gamma d}-1}{1-\rho} \Bigr],
&\rho \ne 1, \\[2ex]
\dfrac{\sigma_S^2}{\Delta_\Gamma}
\Bigl[ \Delta_\Gamma d - 1 + \dfrac{1+\Gamma_{\max}}{1+\Gamma_{\min}}\mathrm{e}^{-\Delta_\Gamma d} \Bigr],
& \rho = 1.
\end{cases}
\label{eq:tighter_reconstruction_denoising_lower_bound}
\end{equation}
\end{theorem}
\begin{proof}
    The detailed proof is provided in Appendix \ref{app:proof_reconstruction_denoising_lower_bound}. 
\end{proof}
\begin{figure*}[t] 
	\centering
    \subfigure[DeepJSCC, linear scale.]{
		\label{Fig:mapping :a} 
		\includegraphics[width=0.235\linewidth]{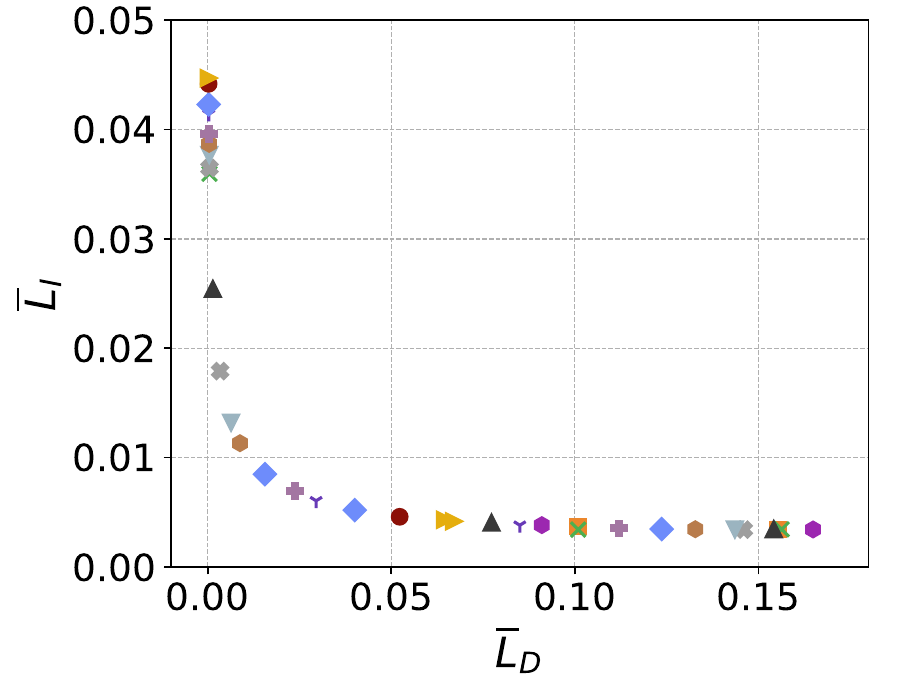}}
		\subfigure[DeepJSCC, log-log scale.]{
			\label{Fig:mapping :b} 
			\includegraphics[width=0.235\linewidth]{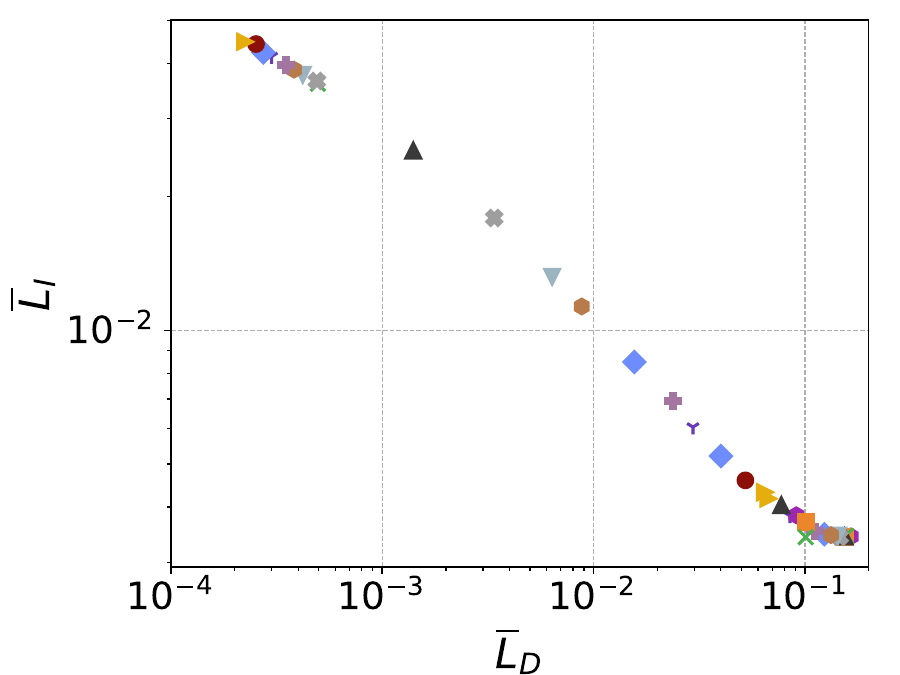}}	
    \subfigure[Scalar Gaussian example.]{
		\label{Fig:mapping :c} 
		\includegraphics[width=0.235\linewidth]{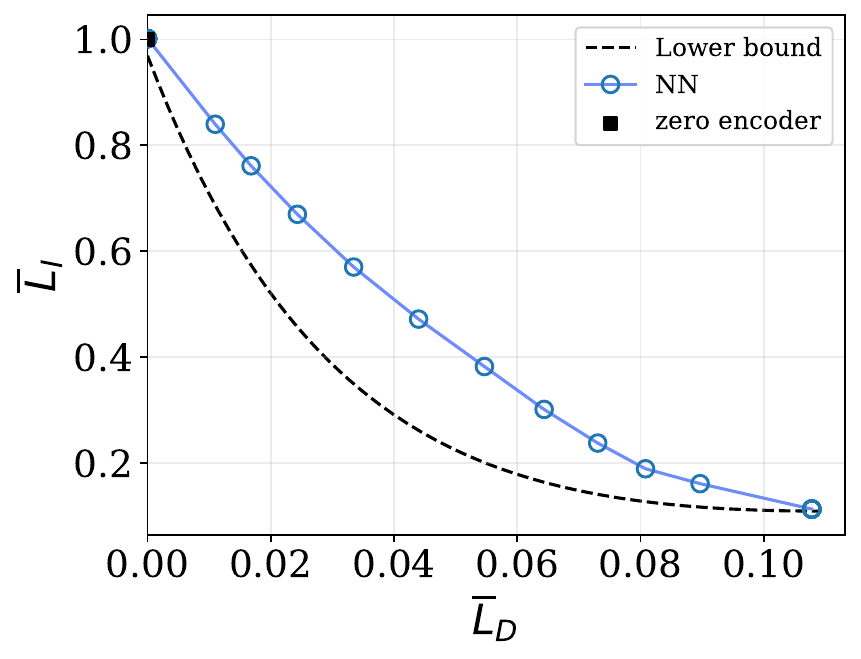}}
		\subfigure[Representative encoder mappings.]{
			\label{Fig:mapping :d} 
			\includegraphics[width=0.235\linewidth]{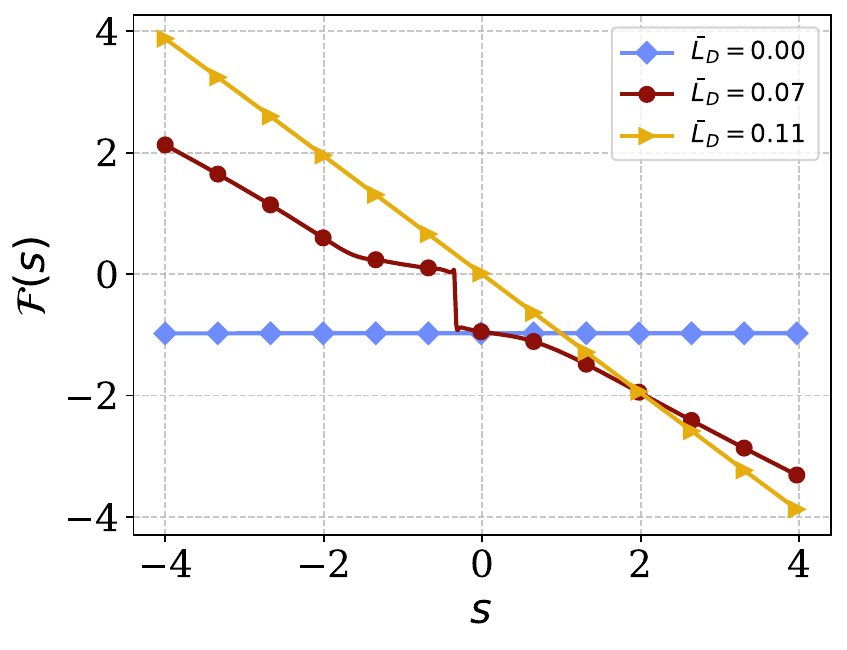}}	
        \vspace{0.5mm}
    \caption{Reconstruction-denoising tradeoff in the practical DeepJSCC system and an idealized scalar Gaussian example. In (c), the SNR ranges from $-15$ to $15$~dB.}\label{Fig: mapping}
\end{figure*}
Theorem~\ref{thm:reconstruction_denoising_lower_bound} gives a lower bound on the Bayes-optimal reconstruction distortion under a prescribed denoising-error budget in this idealized Gaussian-source AWGN model. A tighter denoising constraint reduces the admissible set of encoders; relaxing it enlarges that set and cannot increase $Q(d)$. 

Fig.~\ref{Fig: mapping} illustrates the tradeoff in both the practical DeepJSCC system and a scalar Gaussian example. For DeepJSCC, Fig.~\ref{Fig:mapping :a} shows the operating points on a linear scale, while Fig.~\ref{Fig:mapping :b} shows the same results on a log-log scale. The approximately linear trend on the log-log scale suggests a power-law relationship between $\bar{L}_{D}$ and $\bar{L}_{I}$ over the nontrivial range of $\bar{L}_{D}$.
For the idealized example, we consider $s\sim\mathcal{N}(0,1)$ and $\rho=1$. 
The encoder, denoiser, and decoder are constructed by stacking multilayer perceptron (MLP) layers.
They are optimized by learning. Each operating point in Fig.~\ref{Fig:mapping :c} is obtained by training a separate model with a specific loss weight $\lambda$; Fig.~\ref{Fig:mapping :d} shows representative encoder mappings. Since $\lambda$ weights the image reconstruction loss in \eqref{eq:overall_loss}, a small $\lambda$ emphasizes feature denoising and yields an approximately constant mapping. A large $\lambda$ prioritizes information preservation and yields a mapping closer to the identity function. An intermediate $\lambda$ balances the two objectives.
\section{Performance Analysis}
\label{sec:sic_performance_analysis}

To characterize the effective SNR attained by the parallel SIC receiver, we track the MSE of its feature estimates. At a fixed point, let $\mathbf{m}_k^*$ and $\hat{\mathbf{f}}_{k,\mathrm{ext}}^*$ denote the feedback and extrinsic messages defined in \eqref{eq:damped_message} and \eqref{eq:extrinsic_estimate}, respectively.
For a fixed damping factor
$0<\zeta\leq 1$, the damped update in \eqref{eq:damped_message} gives
\begin{equation}
\begin{aligned}
\mathbf m_k^*
=(1-\zeta)\mathbf m_k^*+\zeta\hat{\mathbf f}_{k,\mathrm{ext}}^* \Rightarrow
\mathbf m_k^*=\hat{\mathbf f}_{k,\mathrm{ext}}^*.
\end{aligned}
\label{eq:pa_damping_fixed_point}
\end{equation}
Thus, damping preserves the fixed-point relation whenever the iterations converge, although it can affect their transient stability. For the state evolution below, we set $\zeta=1$, so that $\mathbf{m}_k^{(t)}=\hat{\mathbf{f}}_{k,\mathrm{ext}}^{(t)}$ at every iteration. The fixed-point relation remains applicable to the damped receiver upon convergence.


We define the input, posterior, and extrinsic MSEs per real feature coordinate as
\begin{align}
v_k^{(t)}
&\triangleq \frac{1}{2N}\mathbb E
\bigl\|\tilde{\mathbf f}_k^{(t)}-\mathbf f_k\bigr\|^2,
\label{eq:pa_input_mse}\\
d_k^{(t)}
&\triangleq \frac{1}{2N}\mathbb E
\bigl\|\hat{\mathbf f}_k^{(t)}-\mathbf f_k\bigr\|^2,
\label{eq:pa_posterior_mse}\\
u_k^{(t)}
&\triangleq \frac{1}{2N}\mathbb E
\bigl\|\hat{\mathbf f}_{k,\mathrm{ext}}^{(t)}-\mathbf f_k\bigr\|^2.
\label{eq:pa_extrinsic_mse}
\end{align}
Their limiting values are denoted by $v_k^*$, $d_k^*$, and $u_k^*$.

The interleaving results in Section~\ref{sec: sic method} motivate a Gaussian approximation for interference, but they do not establish an exact distribution for the residual after cancellation. For this analysis, we assume that the post-cancellation disturbance is independent of the desired feature and is zero-mean, isotropic real Gaussian with variance $v_k^{(t)}$ per coordinate. Thus, $\tilde{\mathbf{f}}_k^{(t)}$ conditioned on $\mathbf{f}_k$ is modeled as $\mathcal{N}(\mathbf{f}_k,v_k^{(t)}\mathbf{I}_{2N})$. Because $\mathbb{E}\|\mathbf{f}_k\|_2^2/(2N)=1$, the corresponding effective SNR is $\gamma_k^{(t)}=1/v_k^{(t)}$.
The normalization in \eqref{eq:feature_normalization} uses the instantaneous feature power. To obtain a scalar MSE relation, we replace that random power by its ensemble mean $1+v_k^{(t)}$, giving $\bar{\mathbf{f}}_k^{(t)}\approx\tilde{\mathbf{f}}_k^{(t)}/\sqrt{1+v_k^{(t)}}$. This replacement is an additional approximation at finite $2N$. Writing $v=v_k^{(t)}$ and $\boldsymbol\delta\sim\mathcal{N}(\mathbf{0},\mathbf{I}_{2N})$, the normalized-input MSE becomes
\begin{equation}
\begin{aligned}
D_{\mathrm{in}}(v)
&\triangleq
\frac{1}{2N}\mathbb E
\left\|\frac{\mathbf f+\sqrt v\,\boldsymbol\delta}
{\sqrt{1+v}}-\mathbf f\right\|_2^2\\
&=2\left(1-\frac{1}{\sqrt{1+v}}\right).
\end{aligned}
\label{eq:pa_normalized_input_mse}
\end{equation}

We next relate the denoiser error to the extrinsic error. Assuming accurate SNR estimation and an ideal conditional MMSE denoiser, we have
$\hat{\mathbf f}_k^{(t)}=
\mathbb E[\mathbf f_k\mid\bar{\mathbf f}_k^{(t)},v_k^{(t)}]$,
where the orthogonality principle gives
\begin{equation}
\begin{aligned}
\mathbb E\bigl[
(\mathbf b_k^{(t)})^{\mathsf T}
(\hat{\mathbf f}_k^{(t)}-\bar{\mathbf f}_k^{(t)})
\bigr]=0\Rightarrow
\frac{1}{2N}\mathbb E\bigl[
(\mathbf b_k^{(t)})^{\mathsf T}\mathbf a_k^{(t)}
\bigr]&=d_k^{(t)},
\end{aligned}
\label{eq:pa_mmse_orthogonality}
\end{equation}
where $\mathbf{a}_k^{(t)}$ and $\mathbf{b}_k^{(t)}$ are the residual terms defined in \eqref{eq: definition of a} and \eqref{eq: definition of b}.  
The extrinsic error satisfies
\begin{equation}
\hat{\mathbf f}_{k,\mathrm{ext}}^{(t)}-\mathbf f_k
=\frac{\mathbf b_k^{(t)}-\rho_k^{(t)}\mathbf a_k^{(t)}}
{1-\rho_k^{(t)}}.
\label{eq:pa_extrinsic_error}
\end{equation}
Under this MMSE assumption, $\rho_k^{(t)}=d_k^{(t)}/D_{\mathrm{in}}(v_k^{(t)})$. Provided $D_{\mathrm{in}}(v_k^{(t)})>d_k^{(t)}$, \eqref{eq:pa_mmse_orthogonality} gives the extrinsic MSE as
\begin{equation}
\begin{aligned}
u_k^{(t)}
&=\frac{d_k^{(t)}-2\rho_k^{(t)}d_k^{(t)}
+(\rho_k^{(t)})^2D_{\mathrm{in}}(v_k^{(t)})}
{(1-\rho_k^{(t)})^2}\\
&=\frac{D_{\mathrm{in}}(v_k^{(t)})d_k^{(t)}}
{D_{\mathrm{in}}(v_k^{(t)})-d_k^{(t)}}.
\end{aligned}
\label{eq:pa_extrinsic_transfer}
\end{equation}

Under the undamped recursion, i.e., $\mathbf{m}_j^{(t)}=\hat{\mathbf{f}}_{j,\mathrm{ext}}^{(t)}$, substituting this message into \eqref{eq:parallel_ic} relates the next input MSE to the current extrinsic MSEs:
\begin{align}\label{eq: update principle of vt1}
v_k^{(t+1)}=\frac{\sigma_{\mathrm{R}}^2+\sum_{j\ne k}\alpha_j^2u_j^{(t)}+\Delta_k^{(t)}}{\alpha_k^2},
\end{align}
Here, $\mathbf{c}_{j\to k}^{(t)}=\alpha_j\mathcal{T}_k^{-1}\!\left(e^{\mathrm{j}(\phi_j-\phi_k)}\mathcal{T}_j(\hat{\mathbf{f}}_{j,\mathrm{ext}}^{(t)}-\mathbf{f}_j)\right)$ is the residual contribution of user $j$ in the observation of user $k$. The cross terms are
\begin{align}
\Delta_k^{(t)}
&=\frac{1}{2N}\sum_{\substack{j,l\neq k\\j\neq l}}
\mathbb{E}\!\left[(\mathbf{c}_{j\to k}^{(t)})^{\mathrm{T}}\mathbf{c}_{l\to k}^{(t)}\right]-\frac{1}{N}\sum_{j\neq k}
\mathbb{E}\!\left[{\mathbf{n}}^{\mathrm{T}}\mathbf{c}_{j\to k}^{(t)}\right].
\end{align}
Motivated by the mixing induced by user-specific interleavers and our own experimental observations, $|\Delta_k^{(t)}|$ is small relative to the sum
of the noise power and the individual residual-interference powers over the operating regimes considered. Accordingly,
we neglect $\Delta_k^{(t)}$ in the following analysis.

Let $d(v)$ denote the posterior feature MSE measured for the trained denoiser at effective SNR $\gamma=1/v$. We fit the measured MSE curve as $d(v)=a+bv/(1+cv)$, where $a$, $b$, and $c$ are fitting parameters. If the denoiser is the conditional MMSE estimator, $d(v)$ is its MMSE function; otherwise, using this curve in the MMSE-derived extrinsic relation is an approximation. The resulting fixed-point model is defined where $d(v)<D_{\mathrm{in}}(v)$.

\begin{figure*}[t] 
	\centering
    \subfigure[PSNR, $K=4$.]{
		\label{Fig:awgn k=4 psnr} 
		\includegraphics[width=0.235\linewidth]{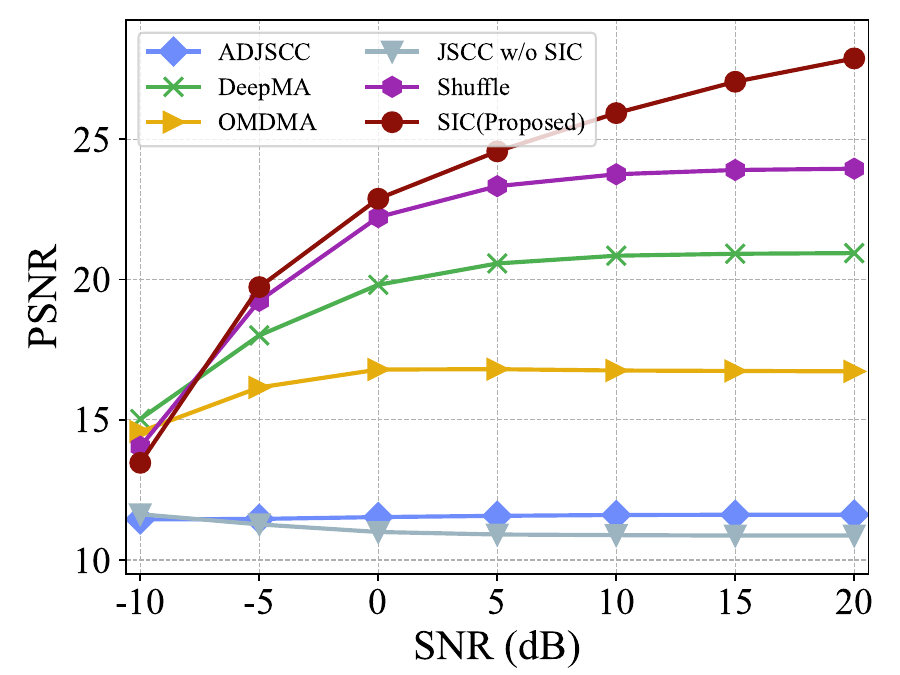}}
		\subfigure[SSIM, $K=4$.]{
			\label{Fig:awgn k=4 ssim} 
			\includegraphics[width=0.235\linewidth]{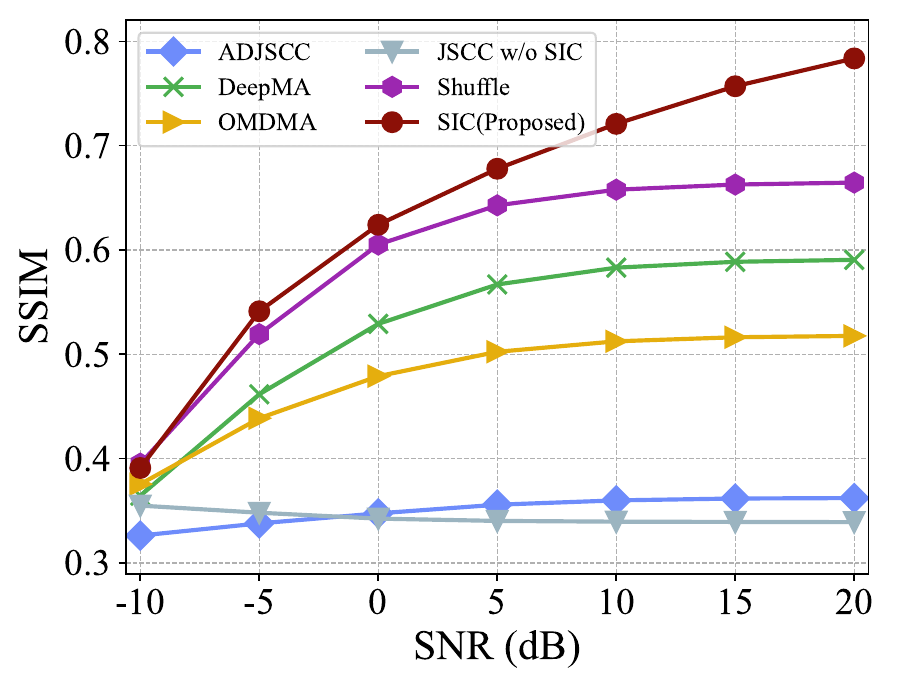}}	
    \subfigure[PSNR, SNR$=20$ dB.]{
		\label{Fig:awgn snr=20 psnr} 
		\includegraphics[width=0.235\linewidth]{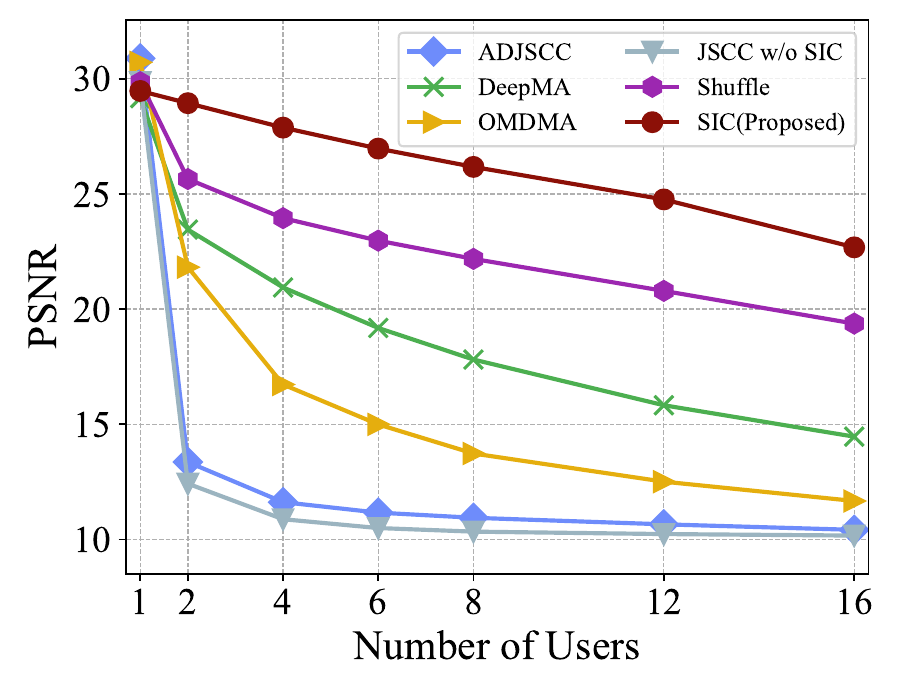}}
		\subfigure[SSIM, SNR$=20$ dB.]{
			\label{Fig:awgn snr=20 ssim} 
			\includegraphics[width=0.235\linewidth]{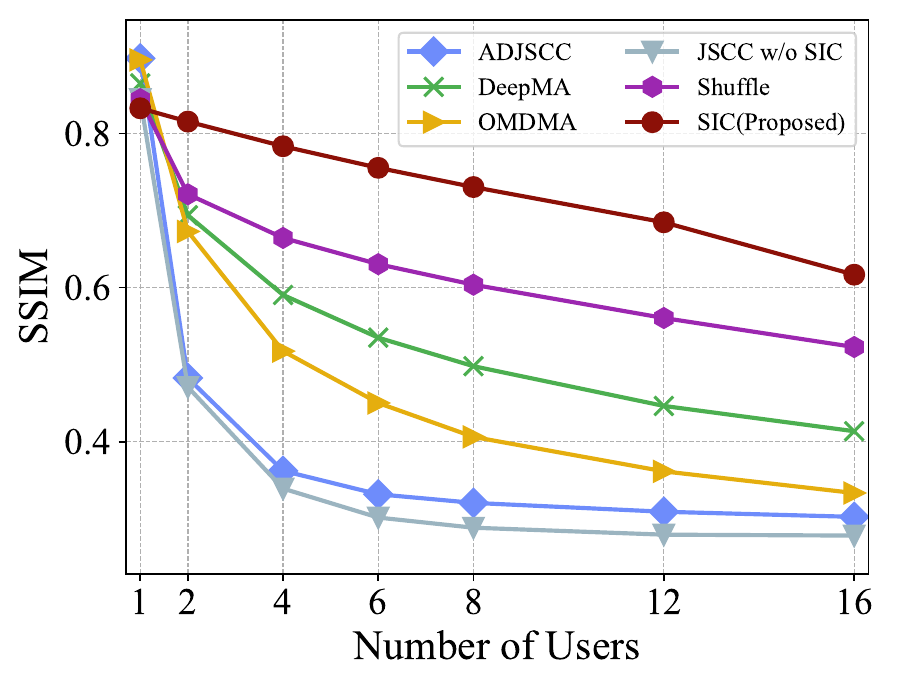}}	
        \vspace{0.5mm}
    \caption{{Performance comparison under $h_k=1, \forall k$.}}	\label{Fig: awgn experiment}
\vspace{-5mm}
\end{figure*}
\begin{figure*}[t] 
	\centering
    \subfigure[PSNR, $K=4$.]{
		\label{Fig:rayleigh k=4 psnr} 
		\includegraphics[width=0.235\linewidth]{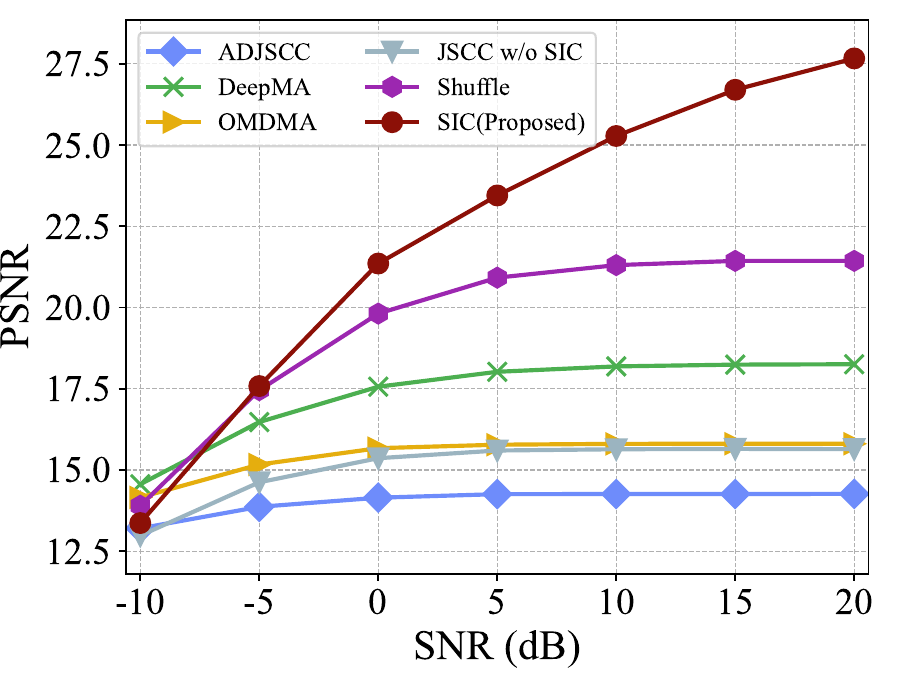}}
		\subfigure[SSIM, $K=4$.]{
			\label{Fig:rayleigh k=4 ssim} 
			\includegraphics[width=0.235\linewidth]{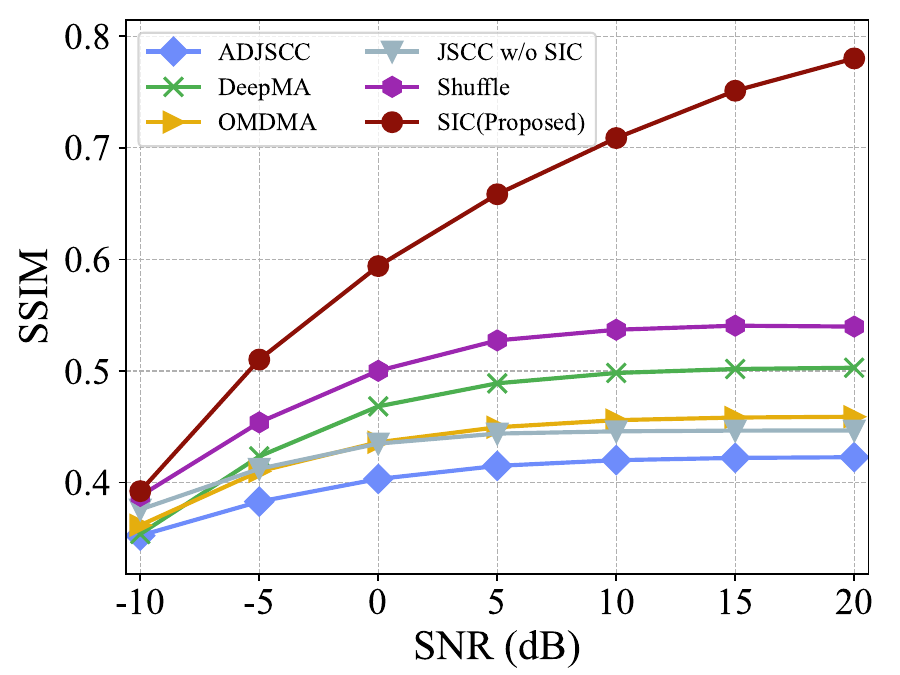}}	
    \subfigure[PSNR, SNR$=20$ dB.]{
		\label{Fig:rayleigh snr=20 psnr} 
		\includegraphics[width=0.235\linewidth]{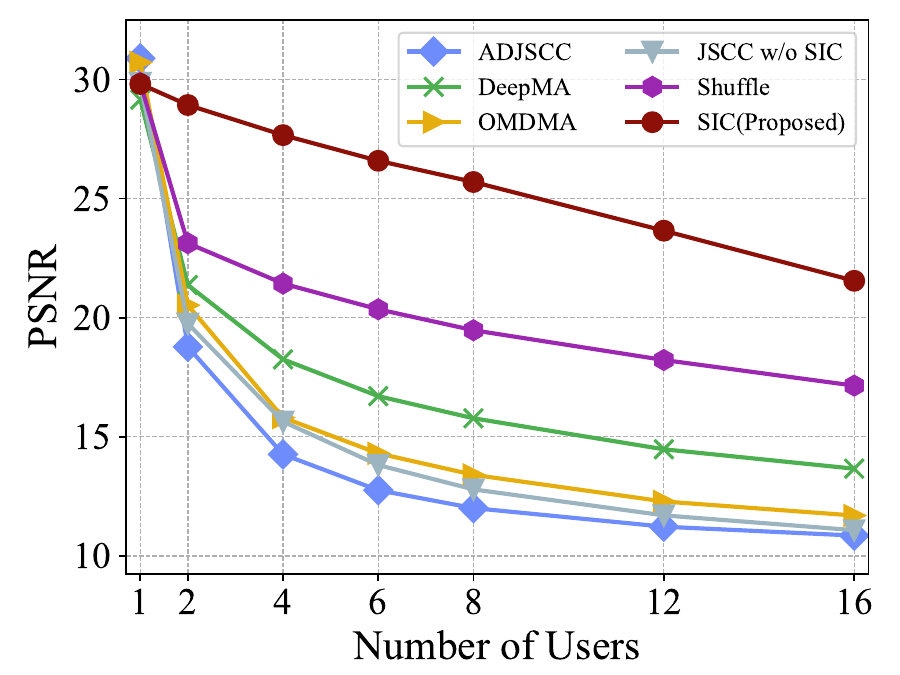}}
		\subfigure[SSIM, SNR$=20$ dB.]{
			\label{Fig:rayleigh snr=20 ssim} 
			\includegraphics[width=0.235\linewidth]{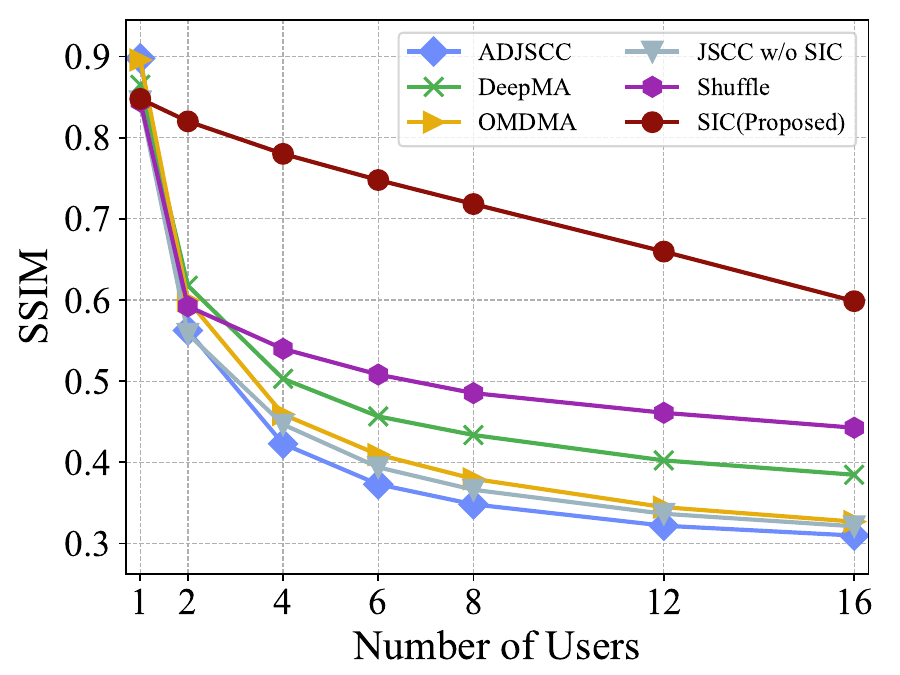}}	
        \vspace{0.5mm}
    \caption{{Performance comparison under $h_k\sim \mathcal{CN}(0,1)$.}}	\label{Fig: rayleigh experiment}
\vspace{-5mm}
\end{figure*}
Combining \eqref{eq:pa_extrinsic_transfer} and \eqref{eq: update principle of vt1} with $\Delta_k^{(t)}\approx 0$ yields the following model for the fixed point:
\begin{align}
v_k^*&=\frac{\sigma_{\mathrm{R}}^2+\sum_{j\ne k} \alpha_j^2u_j^*}{\alpha_k^{2}}, \forall k, \label{definition of vstar}\\
u_k^*&=\frac{
2\left(\sqrt{1+v_k^*}-1\right)d(v_k^*)}{2\left(\sqrt{1+v_k^*}-1\right)-d(v_k^*)\sqrt{1+v_k^{*}}}.
\end{align}
For equal received amplitudes $\alpha_k=\alpha$ and a symmetric fixed point $v_k^*=v^*$ for all $k$, these relations reduce to $\Phi_K(v^*)=\sigma_{\mathrm{R}}^2/\alpha^2$, where
{
\small{
\begin{align}\label{eq: convergence analysis}
\Phi_K(v)=v-(K-1)\frac{2\left(\sqrt{1+v}-1\right)\left(a+\dfrac{bv}{1+cv}\right)}{2\left(\sqrt{1+v}-1\right)-\sqrt{1+v}\left(a+\dfrac{bv}{1+cv}\right)}.
\end{align}
    }
}
\begin{remark}
\emph{
Eq.~\eqref{eq: convergence analysis} reveals a tradeoff between user load, channel SNR, and denoising performance. For a prescribed effective SINR $1/v^*$, the symmetric fixed-point relation requires $\alpha^2/\sigma_{\mathrm{R}}^2=[v^*-(K-1)u^*]^{-1}$, where $u^*$ is the common extrinsic MSE. For a fixed denoiser and a positive denominator, maintaining this operating point requires increasingly larger channel SNR increments as the user load grows. Reducing $d(v^*)$ lowers $u^*$ and relaxes this SNR-load tradeoff, identifying feature denoisability as a determinant of multi-user scalability.}
\end{remark}

\section{Numerical Results}\label{sec: numerical results}
In this section, we present a series of experiments to evaluate the performance of the proposed scheme.
\subsection{Experimental Setup}
\noindent\textbf{System Configuration:}
As described in Section \ref{sec:system-model}, a single-antenna receiver simultaneously serves $K$ single-antenna transmitters. The DeepJSCC model, feature denoiser, and SNR estimator are jointly trained as described in Section \ref{subsec: training strategies}. The trained models are then reused across different CBRs, SNRs, and numbers of users without retraining. The training SNR ranges from $-15$ to $15$~dB, while the CBR ranges from $0.0156$ to $0.167$, corresponding to $24$-$256$ active feature channels.

\noindent\textbf{Benchmark Schemes:}
The proposed scheme is compared with the following multiple-access baselines:
\emph{Adaptive DeepJSCC (ADJSCC)}~\cite{zhang2023deepma}: A single ADJSCC model trained over AWGN channels is shared by all users without explicitly accounting for multi-user interference during training;
\emph{JSCC w/o SIC}: This baseline uses the same setting as ADJSCC but adopts the JSCC model described in Section \ref{subsubsec: jscc model};
\emph{Shuffle-based scheme} \cite{zhang2025rethinking}: A common JSCC model is shared by all users, while user-specific random permutation patterns are employed to distinguish their transmitted features; 
\emph{Orthogonal model division multiple access (OMDMA)}~\cite{liang2024orthogonal}: Multiple ADJSCC encoder-decoder pairs are trained independently and assigned to different users, resulting in user-specific model parameters;
\emph{DeepMA} \cite{zhang2023deepma}: Multiple user-specific ADJSCC encoder-decoder pairs are jointly trained, with multi-user interference explicitly incorporated into the training process.
For all learning-based benchmark schemes, training is based on image-reconstruction MSE.

\noindent\textbf{Evaluation Settings:}
All evaluations are conducted on the Common Objects in Context (COCO) 2017 validation set, which contains $5{,}000$ images. Each image is center-cropped and resized to $256\times256$ pixels. The peak signal-to-noise ratio (PSNR) and structural similarity index measure (SSIM) are employed as the evaluation metrics.
\begin{figure*}[t] 
	\centering
    \subfigure[SNR$=20$ dB, $K=1\sim16$.]{
		\label{Fig:ablation a} 
		\includegraphics[width=0.235\linewidth]{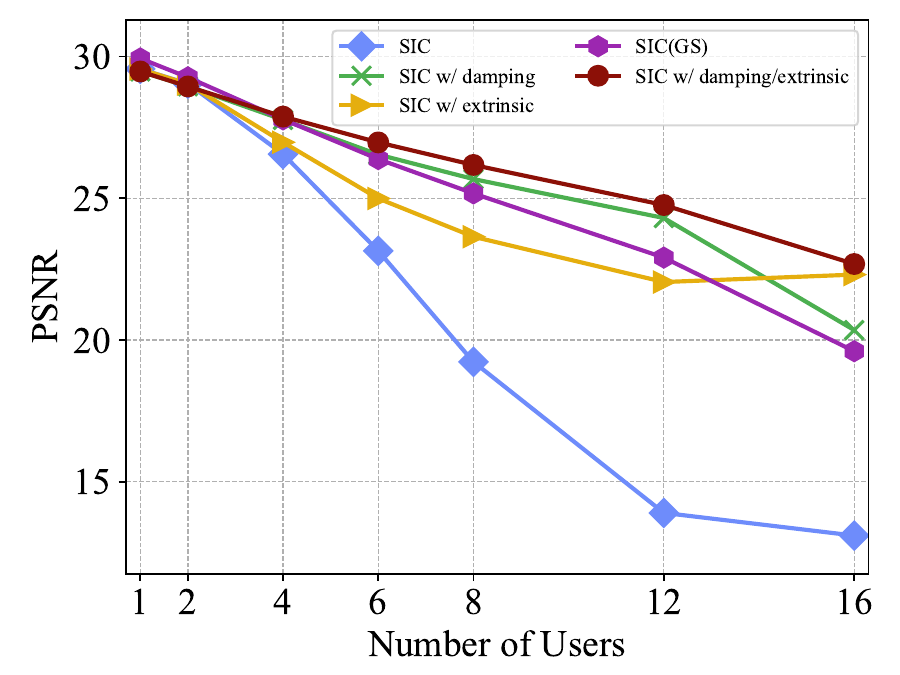}}
		\subfigure[SNR$=20$ dB, $K=8$.]{
			\label{Fig:ablation b} 
			\includegraphics[width=0.235\linewidth]{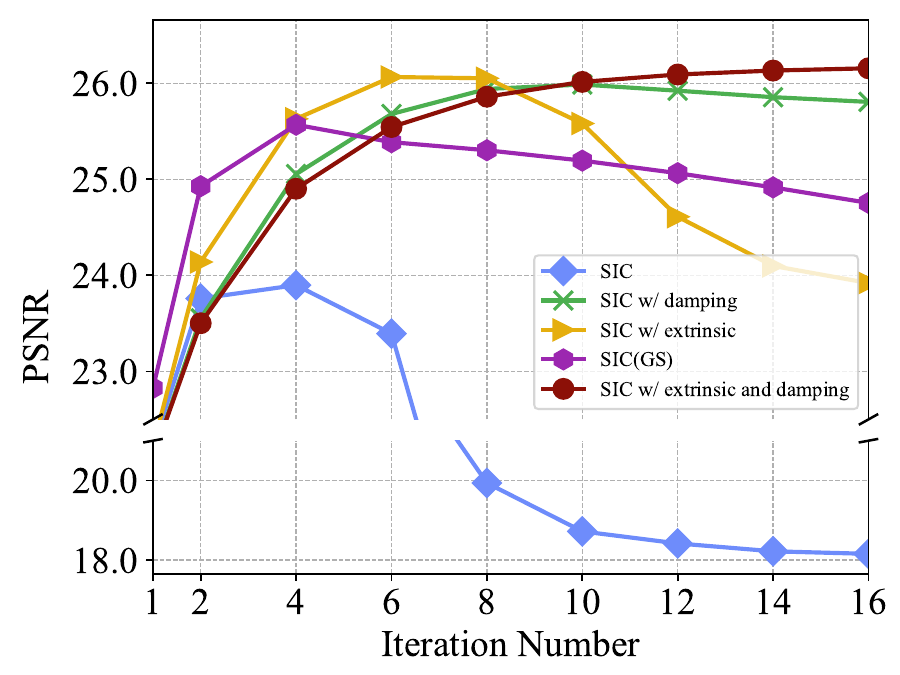}}	
		\subfigure[SNR$=20$ dB, $K=8$.]{
			\label{Fig:ablation c} 
			\includegraphics[width=0.235\linewidth]{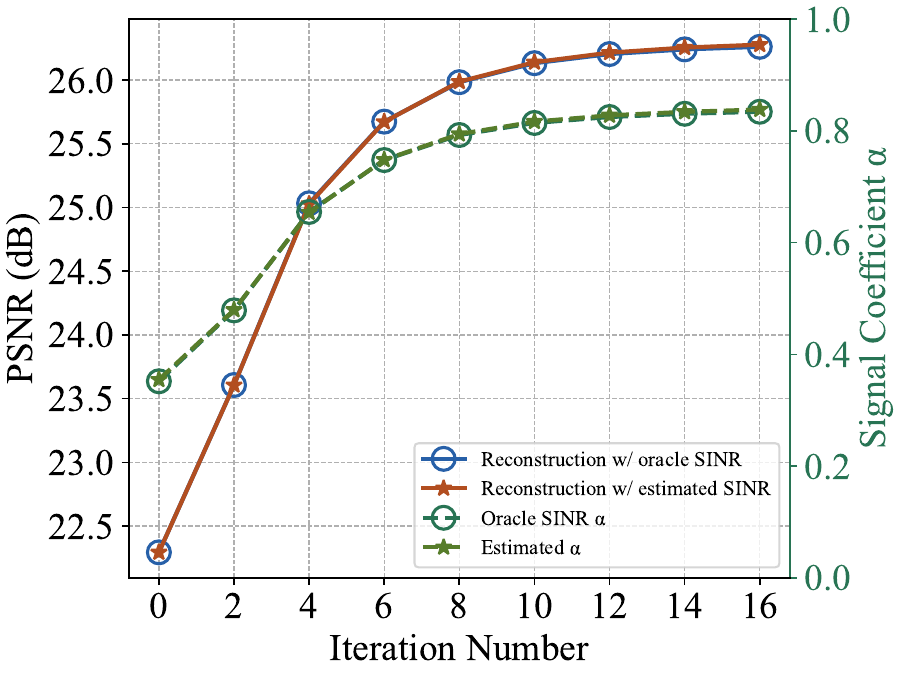}}	
		\subfigure[SNR$=20$ dB, $K=8$.]{
			\label{Fig:ablation d} 
			\includegraphics[width=0.240\linewidth]{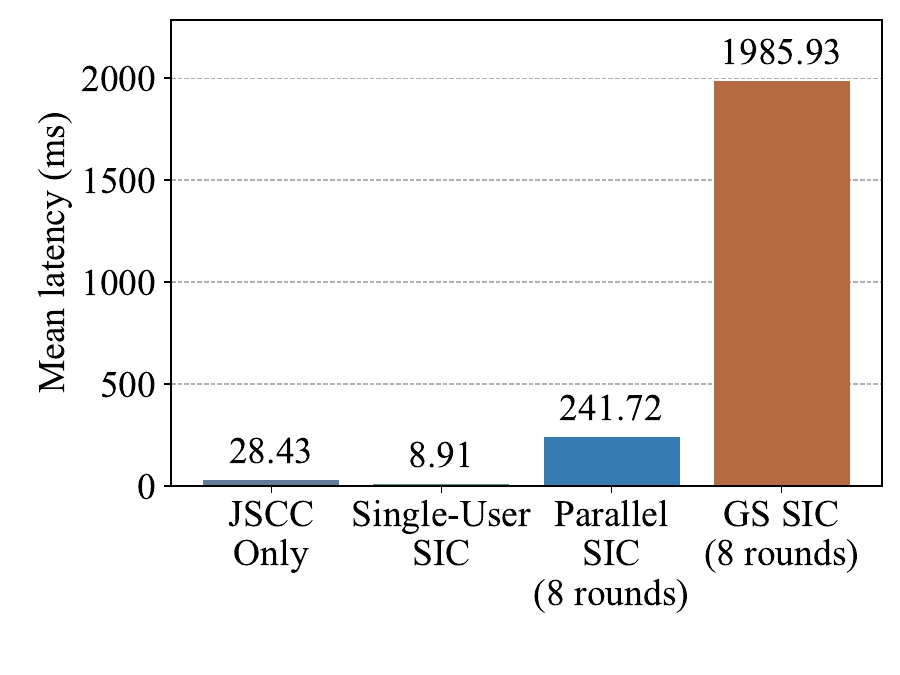}}	
        \vspace{1.5mm} 
    \caption{\small{Ablation and inference-latency results. (a) Reconstruction PSNR versus the number of users. (b) Reconstruction PSNR versus SIC iteration. (c) Reconstruction PSNR and signal coefficient under oracle and estimated SINR conditioning. (d) Mean inference latency of JSCC-only, single-user SIC, parallel SIC, and GS-based SIC.}}\label{Fig: ablation study}
    \vspace{-5mm}
\end{figure*}
\subsection{Performance Over Multiple-Access Channels}

We evaluate image reconstruction over equal-gain AWGN and Rayleigh fading channels. In both settings, the transmit powers are fixed at $p_k=1$ for all $k$. Under Rayleigh fading, the resulting received-power imbalance among users arises solely from their random channel gains.

Fig. \ref{Fig: awgn experiment} shows that ADJSCC and JSCC w/o SIC perform poorly under equal-gain multi-user superposition. This behavior has two causes. First, the user signals are fully superposed in \eqref{eq:received_signal}. Directly decoding each user from $\mathbf{y}$ therefore yields an effective SINR of
   $\mathrm{SINR}_k
    =
    \frac{1}{K-1+\sigma_{\mathrm{R}}^2}$,
where the channel SNR is defined as $1/\sigma_{\mathrm{R}}^2$ for $p_k=h_k=1$. For example, when $K=4$ and the channel SNR is $20$~dB, the effective SINR is approximately $-4.77$ dB. Second, as all users share the same JSCC model, their transmitted features contain no user-specific signatures. The structured inter-user interference is therefore difficult to distinguish from the desired feature and can be more detrimental than Gaussian noise of the same power.
OMDMA and DeepMA partially alleviate this problem through user-specific JSCC models, but maintaining separate model parameters limits their scalability as the number of users grows. Their performance improvement is also limited in Fig. \ref{Fig:awgn k=4 psnr}. The shuffle-based scheme instead assigns each user an independent permutation pattern, distinguishing users without personalized JSCC models and converting structured inter-user interference into approximately Gaussian disturbances. 
Because this transformation does not improve the effective SINR, its performance saturates with increasing channel SNR in Fig. \ref{Fig:awgn k=4 psnr} and degrades rapidly as more users are added in Fig. \ref{Fig:awgn snr=20 psnr}.
At $K=1$ and a channel SNR of $20$~dB, the proposed scheme incurs a reconstruction penalty relative to ADJSCC, reflecting the reconstruction-denoising tradeoff illustrated in Fig.~\ref{Fig: mapping}: features optimized for denoising need not maximize single-user reconstruction quality. As $K$ increases, however, this denoisability enables the SIC receiver to estimate and cancel interference more effectively. Its reconstruction performance does not exhibit the high-SNR saturation of the shuffle-based scheme over the tested range and degrades more slowly with $K$. Under the same channel conditions, it supports $8$ simultaneous users without additional orthogonal channel resources, with an approximately $3$~dB PSNR reduction relative to its own single-user result.

The multi-user gains persist under Rayleigh fading, as shown in Fig. \ref{Fig: rayleigh experiment}. In particular, Fig. \ref{Fig:rayleigh k=4 psnr} shows a larger performance gain in the high-SNR regime. Users with stronger instantaneous channel gains can be estimated more accurately, allowing their interference to be reconstructed and cancelled more effectively for the remaining users. The results across different numbers of users in Fig. \ref{Fig:rayleigh snr=20 psnr} further show that the proposed SIC scheme retains its advantage under the tested random channel variations and received-power imbalances.
\subsection{Ablation Study}

The ablation study isolates the contributions of extrinsic-information extraction and damping to the SIC receiver. The {SIC} baseline uses parallel interference cancellation without either operation. {SIC (GS)} instead updates users sequentially using the most recent estimates of the other users, requiring $K$ sequential denoiser evaluations per iteration. The parallel variants remove this serial dependency by processing all users in one batched denoiser evaluation. Among these variants, \emph{SIC w/ extrinsic} and \emph{SIC w/ damping} incorporate \eqref{eq:extrinsic_estimate} and \eqref{eq:damped_message}, respectively, while \emph{SIC w/ extrinsic and damping} combines both operations. Fig. \ref{Fig:ablation a} compares their reconstruction PSNR as the number of users increases, and Fig. \ref{Fig:ablation b} tracks the PSNR across iterations.
The basic parallel SIC scheme performs poorly as correlated estimation errors are repeatedly propagated across iterations, resulting in unstable updates. Introducing either extrinsic-information extraction or damping improves reconstruction performance, but neither operation alone prevents the PSNR from declining after an initial increase over the iterations shown. A similar decline occurs for {SIC (GS)}. Combining extrinsic-information extraction with damping suppresses error recirculation more effectively, yielding the best overall performance in Fig. \ref{Fig:ablation a}. In Fig. \ref{Fig:ablation b}, its PSNR continues to improve throughout the observed iteration range, without the subsequent decline seen in the other variants.

Fig. \ref{Fig:ablation c} compares oracle and estimated SINR conditioning over the SIC iterations. The results are averaged over $30$ COCO batches of $32$ images each, with four eight-user groups per batch. The signal coefficient derived from the estimated SINR closely tracks its oracle counterpart, and the corresponding reconstruction PSNR nearly overlaps that obtained with oracle SINR. Thus, SINR estimation introduces little reconstruction penalty in the tested setting. 
Fig. \ref{Fig:ablation d} compares inference latency on an NVIDIA RTX PRO6000 GPU after compiling both the denoiser and the JSCC model for acceleration. Reported times are averaged over $15$ repetitions after warmup. A complete JSCC forward pass takes $28.43$~ms, whereas one single-user SIC denoising step takes $8.91$~ms. At $K=8$ and eight iterations, parallel SIC takes $241.72$~ms, compared with $1985.93$~ms for GS-based SIC. The parallel receiver therefore incurs latency beyond a single JSCC pass but reduces the eight-iteration SIC latency by approximately $8.2$ times relative to the sequential GS update.
\subsection{Performance Analysis}
\begin{figure}[h] 
		\centering
		\includegraphics[width=1\linewidth]{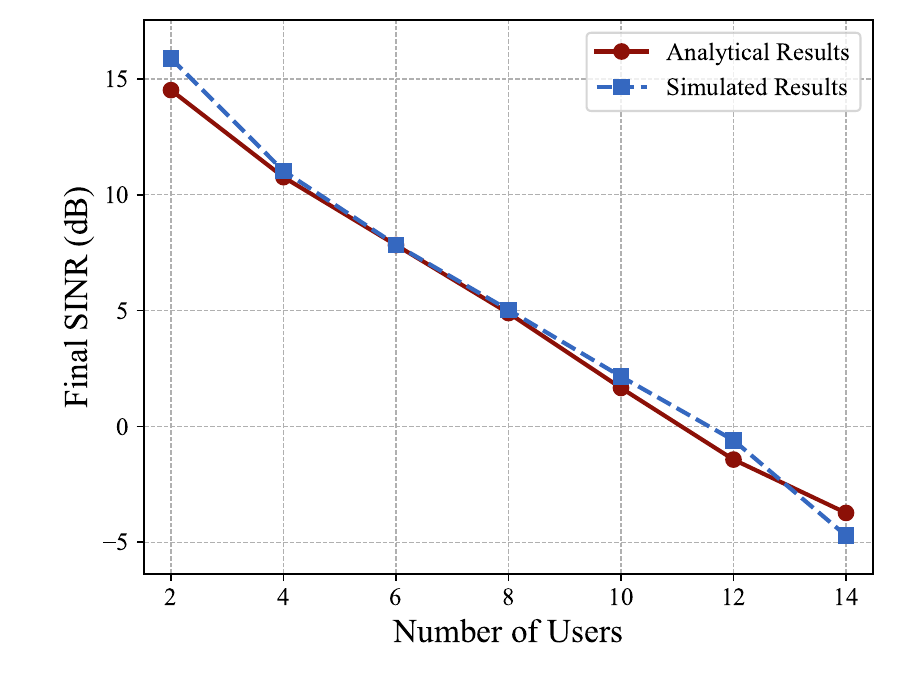}
		\vspace{0.5mm}
        \caption{Validation of performance analysis.}\label{Fig:performance analysis}
		\end{figure}
We next assess the fixed-point approximation discussed in Section \ref{sec:sic_performance_analysis}. Fig. \ref{Fig:performance analysis} compares its predictions with simulated results at a channel SNR of $20$ dB under equal channel gains, i.e., $h_k=1$ for all $k$, and different numbers of users. For each $K$, the analytical fixed point $v^{*}$ in \eqref{definition of vstar} is obtained by numerically solving
$\Phi_{K}(v^{*})=\frac{\sigma_{\mathrm{R}}^{2}}{\alpha^2}$,
after which the corresponding effective SINR is calculated as
    $\gamma^{*}=\frac{1}{v^{*}}$.
The prediction from \eqref{eq: convergence analysis} follows the simulated trend, with visible discrepancies at the smallest and largest values of $K$. Thus, the fitted fixed-point model provides an approximate characterization of the final effective SINR over the tested user range. Both curves also show an approximately linear decrease in the final effective SINR, expressed in dB, as the number of users increases.

\subsection{Comparison With Orthogonal Multiple Access}
\begin{figure}[t] 
		\centering
		\includegraphics[width=1\linewidth]{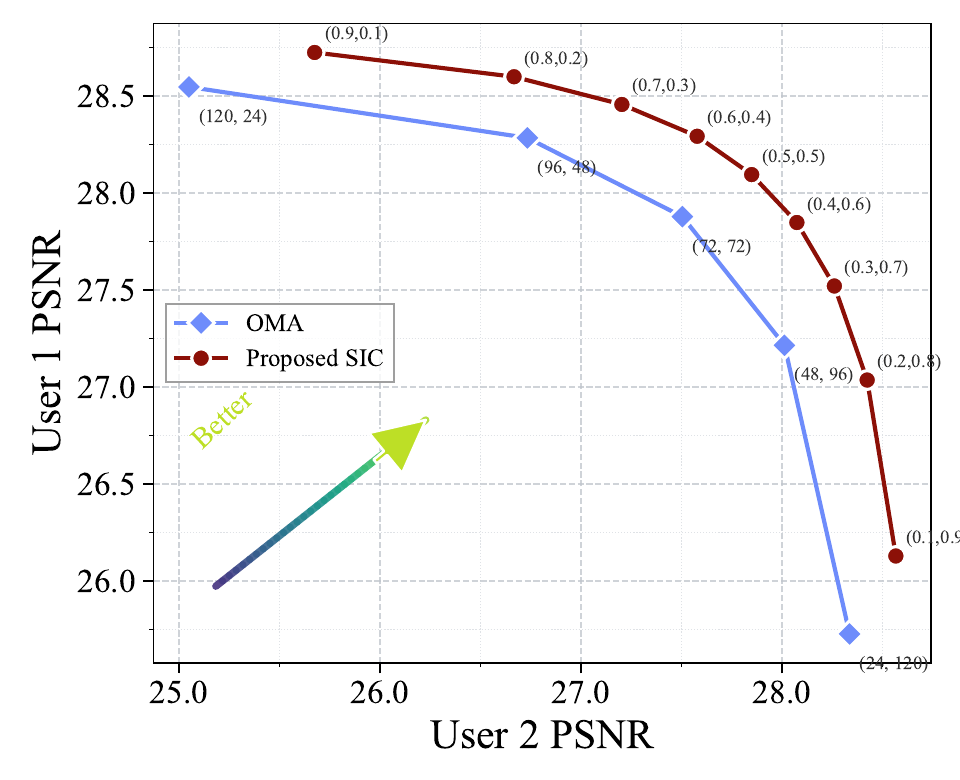}
		\vspace{0.5mm}
        \caption{Pareto performance analysis.}\label{Fig:comparison with oma}
		\end{figure}
This part examines the reconstruction-quality tradeoff between the proposed scheme and orthogonal multiple access (OMA) under the same total channel-resource budget. An input image of size $256\times256$ is encoded into a feature tensor of size $C\times16\times16$, where $C$ determines the CBR. We set the total feature-channel budget to $C_{\mathrm{total}}=128$ and the channel SNR to $0$~dB. Under OMA, the two users receive mutually orthogonal feature-channel resources, with allocations satisfying
$C_{1}+C_{2}=C_{\mathrm{total}}$.
Varying $(C_1,C_2)$ yields different OMA operating points. In the proposed SIC scheme, both users instead transmit over all $C_{\mathrm{total}}$ overlapping feature channels, with their relative priorities controlled by power allocation subject to
$p_{1}+p_{2}=1$. 
Fig. \ref{Fig:comparison with oma} compares the resulting reconstruction-quality regions. The proposed SIC scheme yields an outward-shifted Pareto frontier relative to OMA, indicating a more favorable tradeoff between the reconstruction qualities of the two users under the tested resource budget. This result illustrates the potential of semantic feature interleaving as a multiple-access dimension beyond conventional orthogonal resource partitioning.
\section{Conclusion}\label{sec: conclusion}
This paper introduced SSDMA to support multi-user DeepJSCC transmission over fully overlapping channel resources with a common transceiver. User-specific interleavers distinguish the users without personalized model parameters, while a diffusion-Transformer-assisted parallel SIC receiver iteratively denoises features and cancels interference. Extrinsic-information extraction and damping stabilize these parallel updates. Under an idealized Gaussian-source AWGN model, we derived a lower bound relating feature-denoising error to reconstruction distortion, and the practical DeepJSCC experiments exhibited a corresponding tradeoff. We also obtained an approximate fixed-point characterization of the final effective SINR from the measured denoiser MSE curve. Across the evaluated equal-gain AWGN and Rayleigh fading settings, SSDMA achieved reconstruction gains over the considered multi-user DeepJSCC baselines in interference-dominated regimes. A two-user comparison with OMA showed a more favorable reconstruction-quality tradeoff under the tested resource budget. Because it separates users in the feature domain, SSDMA complements conventional time-, frequency-, and spatial-domain multiple access and can be integrated with their physical-domain resource-allocation mechanisms.
Future work will extend SSDMA to asynchronous and grant-free access with imperfect CSI and dynamic user activity, as well as joint power and resource allocation.
\appendix
\subsection{Proof of Lemma \ref{lem:equivalent_gaussian_observation}}\label{app:proof_equivalent_gaussian_observation}
Let $\Delta\phi_{jk}=\phi_j-\phi_k$ and define
    $\mathbf{E}
    =
    \begin{bmatrix}
        \mathbf{0} & -\mathbf{I}_N\\
        \mathbf{I}_N & \mathbf{0}
    \end{bmatrix}$.
Since $\mathcal{R}(\mathrm{j}\mathcal{C}(\mathbf{x}))
=\mathbf{E}\mathbf{x}$, the interference contributed by user
$j\neq k$ is
\begin{align}
    &\mathcal{T}_k^{-1}\!\left(
        e^{\mathrm{j}\Delta\phi_{jk}}
        \mathcal{T}_j(\mathbf{f}_j)\right) \notag\\
    &\quad=
    \mathcal{I}_k^{-1}
    \bigl(\cos\Delta\phi_{jk}\,\mathbf{I}_{2N}
          +\sin\Delta\phi_{jk}\,\mathbf{E}\bigr)
    \mathcal{I}_j(\mathbf{f}_j).
    \label{eq:rotated_interference}
\end{align}
The matrix multiplying $\mathbf{f}_j$ in
\eqref{eq:rotated_interference} is orthogonal because the interleavers
are permutations and
$\cos\theta\,\mathbf{I}_{2N}+\sin\theta\,\mathbf{E}$ is a
rotation. Equivalently, the phase-rotated term is an orthogonal
transformation of
$\mathcal{I}_k^{-1}(\mathcal{I}_j(\mathbf{f}_j))$.
Under the condition in the lemma, each transformed interfering
feature remains $\mathcal{N}(\mathbf{0},\mathbf{I}_{2N})$.
Independence across users and from the real Gaussian channel noise
implies that their weighted sum plus noise is Gaussian with covariance
$\bigl(\sigma_{\mathrm{R}}^2+\sum_{j\neq k}\alpha_j^2\bigr)
\mathbf{I}_{2N}$, which proves
\eqref{eq:equivalent_user_observation}.

\subsection{Proof of Theorem \ref{thm:reconstruction_denoising_lower_bound}}\label{app:proof_reconstruction_denoising_lower_bound}
To prove Theorem~\ref{thm:reconstruction_denoising_lower_bound}, define
\begin{subequations}
\label{eq:mmse_information_functions}
\begin{align}
    m_{\mathcal{F}}(\gamma)
    &\triangleq L_{D}^{\mathcal{F}}(\gamma),
    \label{eq:normalized_feature_mmse_function}\\
    g_{\mathcal{F}}(\gamma)
    &\triangleq
    \frac{1}{n}I(\mathbf{f};\mathbf{y}_{\gamma}).
    \label{eq:normalized_mutual_information_function}
\end{align}
\end{subequations}
We first establish a lower bound relating $\bar{L}_{I}^{\mathcal{F}}$ to $g_{\mathcal{F}}(\gamma)$.
\begin{lemma}
\label{lem:source_distortion_bound}
\emph{The average source-reconstruction distortion is lower-bounded as
}\begin{equation}
    \bar{L}_{I}^{\mathcal{F}}
    \geq
    \frac{\sigma_{S}^{2}}{\Delta_{\Gamma}}
    \int_{\Gamma_{\mathrm{min}}}^{\Gamma_{\mathrm{max}}}
    \exp\!\left[-2\rho g_{\mathcal{F}}(\gamma)\right]d\gamma.
    \label{eq:average_source_distortion_bound}
\end{equation}
\end{lemma}
We next bound $g_{\mathcal{F}}(\gamma)$.
\begin{lemma}
\label{lem:mutual_information_envelope}
\emph{Consider an encoder feasible for
\eqref{eq:reconstruction_denoising_tradeoff}, with
$d\in[0,d_{\mathrm{max}}]$. For every
$\gamma\in[\Gamma_{\mathrm{min}},\Gamma_{\mathrm{max}}]$, we have
}\begin{align}
    g_{\mathcal{F}}(\gamma)
    &\leq
    \frac{1}{2}\left[
        \log(1+\Gamma_{\mathrm{min}})
        +\min\!\left\{
            \Delta_{\Gamma}d ,
            \log\!\left(
                \frac{1+\gamma}{1+\Gamma_{\mathrm{min}}}
            \right)
        \right\}
    \right]
    \notag\\
    &=
    \begin{cases}
        \dfrac{1}{2}\log(1+\gamma),
        & \Gamma_{\mathrm{min}}\leq\gamma\leq\tau_{d},\\[1ex]
        \dfrac{1}{2}\bigl[
            \log(1+\Gamma_{\mathrm{min}})+\Delta_{\Gamma}d \
        \bigr],
        & \tau_{d}<\gamma\leq\Gamma_{\mathrm{max}},
    \end{cases}
    \label{eq:mutual_information_envelope}
\end{align}
\emph{where} $\tau_{d}
    \triangleq
    (1+\Gamma_{\mathrm{min}})e^{\Delta_{\Gamma}d }-1
    \in[\Gamma_{\mathrm{min}},\Gamma_{\mathrm{max}}]$.
\end{lemma}

Since $\exp(-2\rho x)$ is monotonically decreasing,
the pointwise envelope in \eqref{eq:mutual_information_envelope} implies
\begin{equation}
    \exp\!\left[-2\rho g_{\mathcal{F}}(\gamma)\right]
    \geq
    \begin{cases}
        (1+\gamma)^{-\rho},
        & \Gamma_{\mathrm{min}}\leq\gamma\leq\tau_{d},\\[1ex]
        (1+\Gamma_{\mathrm{min}})^{-\rho}e^{-\rho\Delta_{\Gamma}d },
        & \tau_{d}<\gamma\leq\Gamma_{\mathrm{max}}.
    \end{cases}
    \label{eq:pointwise_source_distortion_envelope}
\end{equation}
Moreover, according to the definition of $\tau_d$ in Lemma \ref{lem:mutual_information_envelope}, we have 
\begin{equation}
    (1+\Gamma_{\mathrm{min}})^{-\rho}e^{-\rho\Delta_{\Gamma}d }
    =(1+\tau_{d})^{-\rho}.
    \label{eq:threshold_distortion_identity}
\end{equation}
Substituting \eqref{eq:pointwise_source_distortion_envelope} and
\eqref{eq:threshold_distortion_identity} into
Lemma~\ref{lem:source_distortion_bound} yields
\begin{align}
    \bar{L}_{I}^{\mathcal{F}}
    &\geq
    \frac{\sigma_{S}^{2}}{\Delta_{\Gamma}}
    \left[
        \int_{\Gamma_{\mathrm{min}}}^{\tau_{d}}
        (1+\gamma)^{-\rho}\,d\gamma
        +(\Gamma_{\mathrm{max}}-\tau_{d})(1+\tau_{d})^{-\rho}
    \right],
    \label{eq:tighter_lower_bound_derivation}
\end{align}
Substituting $\tau_{d}=(1+\Gamma_{\mathrm{min}})e^{\Delta_{\Gamma}d }-1$ into the right-hand side of \eqref{eq:tighter_lower_bound_derivation} yields \eqref{eq:tighter_reconstruction_denoising_lower_bound}.
Since \eqref{eq:tighter_lower_bound_derivation} holds for every feasible
encoder, taking the infimum over $\mathcal{F}$  proves
Theorem \ref{thm:reconstruction_denoising_lower_bound} and completes the
proof.
\subsection{Proof of Lemmas}
\begin{IEEEproof}[Proof of Lemma~\ref{lem:source_distortion_bound}]
For each $\gamma\in[\Gamma_{\mathrm{min}},\Gamma_{\mathrm{max}}]$, let
$\widehat{\mathbf{s}}_{\gamma}
=\mathbb{E}[\mathbf{s}\mid\mathbf{y}_{\gamma}]$. Since $\mathcal{F}$ is
deterministic and
$\mathbf{s}\rightarrow\mathbf{f}\rightarrow\mathbf{y}_{\gamma}
\rightarrow\widehat{\mathbf{s}}_{\gamma}$ forms a Markov chain, the
data-processing inequality and the Gaussian rate-distortion converse yield
\begin{align}
    g_{\mathcal{F}}(\gamma)
    &=\frac{1}{n}I(\mathbf{f};\mathbf{y}_{\gamma})
    =\frac{1}{n}I(\mathbf{s};\mathbf{y}_{\gamma})
    \notag\\
    &\geq\frac{1}{n}I(\mathbf{s};\widehat{\mathbf{s}}_{\gamma})
    \geq
    \frac{k}{2n}
    \log\!\left(
        \frac{\sigma_{S}^{2}}{L_{I}^{\mathcal{F}}(\gamma)}
    \right).
    \label{eq:data_processing_rate_distortion_bound}
\end{align}
Using $\rho=n/k$ and rearranging
\eqref{eq:data_processing_rate_distortion_bound} gives
\begin{equation}
    L_{I}^{\mathcal{F}}(\gamma)
    \geq
    \sigma_{S}^{2}
    \exp\!\left[-2\rho g_{\mathcal{F}}(\gamma)\right].
    \label{eq:pointwise_source_distortion_bound}
\end{equation}
Averaging \eqref{eq:pointwise_source_distortion_bound} over the SNR interval
directly gives
\begin{equation}
    \bar{L}_{I}^{\mathcal{F}}
    \geq
    \frac{\sigma_{S}^{2}}{\Delta_{\Gamma}}
    \int_{\Gamma_{\mathrm{min}}}^{\Gamma_{\mathrm{max}}}
    \exp\!\left[-2\rho g_{\mathcal{F}}(\gamma)\right]d\gamma.
\end{equation}
This proves \eqref{eq:average_source_distortion_bound}.
\end{IEEEproof}
\begin{IEEEproof}[Proof of Lemma~\ref{lem:mutual_information_envelope}] 
By the vector mutual information-minimum mean-squared error (I-MMSE) identity~\cite{guo2005mutual}, the functions in \eqref{eq:mmse_information_functions} satisfy
\begin{equation}
    g_{\mathcal{F}}(\gamma)
    =\frac{1}{2}\int_{0}^{\gamma}m_{\mathcal{F}}(u)\,du.
    \label{eq:i_mmse_integral_relation}
\end{equation}


The average denoising constraint in
\eqref{eq:reconstruction_denoising_tradeoff} implies
\begin{equation}
    \int_{\Gamma_{\mathrm{min}}}^{\Gamma_{\mathrm{max}}}
    m_{\mathcal{F}}(u)\,du
    =\Delta_{\Gamma}\bar{L}_{D}^{\mathcal{F}}
    \leq\Delta_{\Gamma}d .
    \label{eq:accumulated_denoising_constraint}
\end{equation}
Together with \eqref{eq:i_mmse_integral_relation}, this implies
\begin{equation}
    2\left[
        g_{\mathcal{F}}(\Gamma_{\mathrm{max}})
        -g_{\mathcal{F}}(\Gamma_{\mathrm{min}})
    \right]
    \leq\Delta_{\Gamma}d .
    \label{eq:mutual_information_increment_constraint}
\end{equation}

We next bound $m_{\mathcal{F}}(\gamma)$. The conditional mean minimizes the MSE and therefore cannot perform worse than the linear estimator $\widetilde{\mathbf{f}}_{\gamma}\triangleq \frac{\sqrt{\gamma}}{1+\gamma}\mathbf{y}_{\gamma}$.
Using the independence of $\mathbf{f}$ and $\mathbf{n}$, we obtain
\begin{align}
    m_{\mathcal{F}}(\gamma)
    &\leq
    \frac{1}{n}\mathbb{E}\!\left[
        \lVert\mathbf{f}-\widetilde{\mathbf{f}}_{\gamma}\rVert_{2}^{2}
    \right]
    \notag\\
    &=\frac{1}{(1+\gamma)^{2}}
    \left(
        \frac{1}{n}\mathbb{E}[\lVert\mathbf{f}\rVert_{2}^{2}]
        +\gamma
    \right)
    \leq\frac{1}{1+\gamma}.
    \label{eq:linear_estimation_mmse_bound}
\end{align}
For any $\gamma\in[\Gamma_{\mathrm{min}},\Gamma_{\mathrm{max}}]$,
\eqref{eq:accumulated_denoising_constraint} and
\eqref{eq:linear_estimation_mmse_bound} yield
\begin{align}
    \int_{\Gamma_{\mathrm{min}}}^{\gamma}m_{\mathcal{F}}(u)\,du
    &\leq
    \min\!\left\{
        \Delta_{\Gamma}d ,
        \int_{\Gamma_{\mathrm{min}}}^{\gamma}\frac{du}{1+u}
    \right\}
    \notag\\
    &=\min\!\left\{
        \Delta_{\Gamma}d ,
        \log\!\left(
            \frac{1+\gamma}{1+\Gamma_{\mathrm{min}}}
        \right)
    \right\}.
    \label{eq:partial_feature_mmse_envelope}
\end{align}
Similarly,
\begin{equation}
    \int_{0}^{\Gamma_{\mathrm{min}}}m_{\mathcal{F}}(u)\,du
    \leq
    \int_{0}^{\Gamma_{\mathrm{min}}}\frac{du}{1+u}
    =\log(1+\Gamma_{\mathrm{min}}).
    \label{eq:preinterval_feature_mmse_envelope}
\end{equation}
Substituting \eqref{eq:partial_feature_mmse_envelope} and
\eqref{eq:preinterval_feature_mmse_envelope} into
\eqref{eq:i_mmse_integral_relation} establishes the first expression in
\eqref{eq:mutual_information_envelope}. The two arguments of the minimum are
equal when
\begin{equation}
    \log\!\left(
        \frac{1+\tau_{d}}{1+\Gamma_{\mathrm{min}}}
    \right)
    =\Delta_{\Gamma}d ,
    \label{eq:threshold_defining_equation}
\end{equation}
which gives the definition of $\tau_d$. 
Finally,
$d\leq d_{\mathrm{max}}$ and \eqref{eq:maximum_average_denoising_mmse} imply
\begin{equation}
    0\leq\Delta_{\Gamma}d 
    \leq
    \log\!\left(
        \frac{1+\Gamma_{\mathrm{max}}}{1+\Gamma_{\mathrm{min}}}
    \right),
    \label{eq:denoising_budget_range}
\end{equation}
and hence
$\Gamma_{\mathrm{min}}\leq\tau_{d}\leq\Gamma_{\mathrm{max}}$.
This proves the piecewise representation in
\eqref{eq:mutual_information_envelope}.

\end{IEEEproof}
\section{Performance Analysis}
\section{Numerical Results}
\section{Conclusion}

\bibliographystyle{ieeetr}


\bibliography{BibDesk_File_v2}
\end{document}